\documentclass[journal]{IEEEtran}

\usepackage{amsmath,amssymb,mathtools,bm}
\usepackage{amsthm}
\usepackage{graphicx}
\usepackage{booktabs}
\usepackage{multirow}
\usepackage{cite}
\usepackage{array}
\usepackage{url}
\usepackage{xcolor}

\usepackage{enumitem}
\usepackage{balance}
\usepackage[caption=false,font=footnotesize,farskip=1pt,captionskip=1pt,nearskip=0pt]{subfig}
\usepackage{bbm}

\newtheorem{proposition}{Proposition}
\newtheorem{lemma}{Lemma}
\newtheorem{corollary}{Corollary}

\newcommand{\tr}{\operatorname{tr}}

\newcommand{\Rnet}{R_{\rm net}}
\newcommand{\Rphy}{R_{\rm PHY}}

\newcommand{\safeincludegraphics}[2][\columnwidth]{%
  \IfFileExists{#2}{\includegraphics[width=#1]{#2}}{%
    \fbox{\parbox[c][3.2cm][c]{0.92\columnwidth}{\centering\footnotesize
    Figure placeholder: \\ \texttt{#2}}}%
  }%
}

\title{Complexity-Constrained Pilot-Length Design for Quantization-Aware Channel Tracking of High-Rate IoT in Distributed Massive MIMO Systems}

\author{Hediyeh~Soltanizadeh and~Ardavan~Rahimian,~\IEEEmembership{Senior Member,~IEEE}%
\thanks{\textit{(Corresponding author: Ardavan Rahimian.)}}%
\thanks{H.~Soltanizadeh is with the School of Electrical Engineering, Iran University of Science and Technology (IUST), Tehran, Iran
(e-mail: he\_soltanizadeh@alumni.iust.ac.ir).}%
\thanks{A.~Rahimian is with the School of Engineering, Ulster University, Belfast BT15 1AP, U.K.
(e-mail: a.rahimian@ulster.ac.uk).}}

\usepackage[stretch=20,shrink=28,step=2]{microtype}
\setlist[enumerate]{leftmargin=*,nosep}
\makeatletter
\renewcommand{\section}{\@startsection{section}{1}{\z@}{5pt plus 2pt minus 2pt}{2pt plus 1pt}{\normalfont\normalsize\centering\scshape}}
\renewcommand{\subsection}{\@startsection{subsection}{2}{\z@}{3pt plus 2pt minus 1pt}{-.65em}{\normalfont\normalsize\itshape}}
\makeatother

\AddToHook{para/begin}{\ifreviewbody\looseness=-1\relax\fi}

\usepackage[hidelinks]{hyperref}
\hypersetup{
  pdftitle={Complexity-Constrained Pilot-Length Design for Quantization-Aware Channel Tracking of High-Rate IoT in Distributed Massive MIMO Systems},
  pdfauthor={Hediyeh Soltanizadeh and Ardavan Rahimian}
}

\ifdefined\pdfglyphtounicode
  \InputIfFileExists{glyphtounicode-cmex.tex}{}{}
\fi

\makeatletter
\def\thm@space@setup{\thm@preskip=3pt plus 1pt\relax\thm@postskip=3pt plus 1pt\relax}
\makeatother

\newenvironment{inlineequation}{\unskip\space\refstepcounter{equation}\(\ignorespaces}{\)\nobreak\hspace{.3em}\textup{(\theequation)}\space\ignorespacesafterend}

\makeatletter
\newif\ifreviewbody
\AddToHook{cmd/selectfont/after}{\ifreviewbody\ifdim\f@size pt=10pt
  \spaceskip=.230em plus .16em minus .10em\relax
  \else\spaceskip=0pt\fi\fi}
\makeatother

\newif\ifreviewrefs
\AddToHook{para/begin}{\ifreviewrefs\looseness=-1\relax\fi}

\makeatletter
\def\@IEEENORMtitlevspace{1.5\baselineskip}
\def\@IEEEMINtitlevspace{1.1\baselineskip}
\makeatother

\AddToHook{env/abstract/begin}{\looseness=-1\relax}
\makeatletter
\renewcommand{\subsubsection}{\@startsection{subsubsection}{3}{\parindent}{2pt plus 1pt}{-.5em}{\normalfont\normalsize\itshape}}
\makeatother

\begin{document}
\maketitle

\begin{abstract}
This paper investigates complexity-constrained pilot-length design for quantization-aware channel tracking in high-rate IoT uplinks with distributed massive MIMO and low-resolution ADCs. Building on previously developed coordinated Q-JCKF and uncoordinated Q-DPDAF trackers, we consider independent pilot activity, decoupled pilot and data activity, pilot reuse, and mobility-aware Gauss-Markov channels. For Q-JCKF, we characterize pilot-length-dependent tracking-error covariance under fixed per-symbol pilot power and fixed total pilot energy; for Q-DPDAF, we derive a posterior-concentration bound on the trace gap between the moment-matched and dominant-hypothesis covariances without assuming pilot-length monotonicity. Integer pilot length is optimized for net uplink sum spectral efficiency under a per-slot filtering-work budget. Near-balanced grouping minimizes the modeled Q-DPDAF workload, while a Lambert-$W$ relaxation and exact integer costs characterize necessary and exact feasibility, respectively. An epoch-wise selector incorporates reconfiguration penalties and tracking-moment transfer, and an adjacent-rate test with a sufficient one-crossing condition enables low-complexity search. Operating-regime analysis separates rate-driven from feasibility-driven transitions across ADC resolution, pilot power, mobility, activity, user load, and processing budget. Numerical results support the covariance and UatF-rate analyses, show epoch-wise feasible adaptation, and reproduce exhaustive decisions over the tested regimes with fewer candidate-rate evaluations, with little sensitivity to the pilot-power convention at the tested operating point.
\end{abstract}

\reviewbodytrue\normalsize

\section{Introduction}

Mobility and limited pilot resources complicate the maintenance of reliable channel state information (CSI) in high-rate Internet of things (IoT) uplinks \cite{SF1400,SF222}. Distributed massive multiple-input multiple-output (mMIMO) can improve coverage through geographically separated access points (APs), but requires channel acquisition and processing across multiple receivers \cite{Abueida2025Survey}. Low-resolution analog-to-digital converters (ADCs) reduce receiver power consumption, while introducing quantization distortion whose variance depends on aggregate received power and converter resolution \cite{SALML24}. Channel tracking must thus account for temporal channel variation and quantization-limited pilot observations across distributed APs. Because pilot and data transmissions are decoupled, a user may transmit data without sending a pilot in the same slot, requiring channel tracking across slots. In crowded high-rate IoT uplinks, the number of users may exceed the available orthogonal pilot sequences, making pilot reuse necessary. Simultaneous transmissions by co-pilot users yield superimposed despread observations and couple their channel updates. The two pilot-access methods differ in the receiver's knowledge of pilot activity: under \emph{coordinated access}, the receiver knows which users transmit pilots in each slot; under \emph{uncoordinated access}, users transmit their assigned pilots without notification \cite{SF24,SF21,SF221}, requiring the receiver to infer their patterns from pilot observations \cite{Djelouat2024Hierarchical}. With low-resolution ADCs, quantization before despreading also makes the effective distortion variance depend on received power from other orthogonal pilot groups.

Pilot length $\tau_p$ governs the allocation of each slot between channel tracking and payload transmission \cite{CCTWZJSW24, PLY26}. Longer pilots provide more orthogonal sequences and, with the prescribed near-balanced grouping, can reduce the number of co-pilot users. They may also improve measurement information, depending on the pilot-power policy and the receiver's knowledge of pilot activity. However, smaller co-pilot groups do not guarantee a monotonic reduction in coherent interference, while increasing $\tau_p$ leaves fewer symbols for data in a fixed-length slot. A pilot length that minimizes tracking-error covariance under specified conditions need not, thus, maximize net spectral efficiency. Pilot length also affects the computational burden of activity-aware tracking. The unpruned quantization-aware distributed probabilistic data association filter (Q-DPDAF) developed for uncoordinated access in \cite{SoltanizadehRahimian2026Tracking} evaluates $2^{K_r}$ pilot-activity hypotheses for a group of $K_r$ users, each with a conditional filtering update. Under the prescribed near-balanced grouping, $\tau_p$ thus influences group sizes and the aggregate filtering workload. The filtering workload associated with the unconstrained rate-maximizing pilot length may violate the per-slot processing budget. 
The design objective is to maximize the net uplink sum spectral efficiency over processing-feasible pilot lengths while adapting to changes in channel statistics, pilot activity, and processing resources.

{\emph{Related Work}}: Pilot-resource optimization has addressed pilot length, sequence assignment, and transmit power under different objectives. Pilot length, user scheduling, and power allocation were jointly optimized to maximize the minimum ergodic downlink rate in user-centric cell-free MIMO \cite{Ming2022PilotLength}. Pilot-length selection and assignment were combined to maximize user admission in finite-blocklength cell-free URLLC, followed  by pilot- and payload-power optimization \cite{Peng2023PilotSharing}. The authors of \cite{Sarker2026PilotResource} instead optimized pilot assignment and power to reduce normalized channel-estimation error. Among rate-oriented formulations, \cite{Ribeiro2024PilotReuse} optimized pilot length for uplink spectral efficiency under intra-cell pilot reuse using an approximate SINR model. That formulation, however, does not address quantization-aware recursive tracking with unknown pilot activity or a filtering-work budget; our design also adopts prescribed near-balanced pilot groups.

Quantization-aware channel estimation and rate analysis have also been studied in cell-free massive MIMO with finite-resolution receivers, including variable-resolution ADCs and bit allocation \cite{Xiong2023ADC}, finite-resolution ADC/DAC architectures \cite{Ma2023FiniteADC}, and low-resolution-ADC uplinks with rate-splitting transmission \cite{Zhang2025RSMA}. These works do not characterize pilot-length-dependent tracking-error covariance for recursive tracking under uncertain pilot activity. Unknown pilot patterns have motivated joint activity detection and channel estimation in massive random access. Joint activity detection and channel estimation with low-resolution ADCs were investigated in \cite{XLLSL23} using sparsity-aware MAP estimation. Structured sparse recovery was applied to asynchronous cell-free access in \cite{Zhao2025Async}, while common-sparsity message passing and clustered inference were developed in \cite{Zhang2025CommonSparsity} and \cite{Marata2024Clustered}, respectively. These approaches address activity uncertainty and channel inference, but do not directly consider pilot-length design for recursive channel tracking when pilot and data activities are decoupled.

Mobility has motivated recursive channel tracking and pilot-management schemes. Data-aided trackers were developed in \cite{Chopra2024Tracking} for time-varying massive-MIMO channels, while Kalman filtering was applied in \cite{Yu2024RISKalman} to RIS-assisted cascaded channels in the presence of pilot contamination. Pilot reassignment and AP clustering were investigated for soft handover in mobile mmWave cell-free networks \cite{Zaher2024SoftHandover}. Temporal correlation of device activity across frames was exploited in \cite{Huang2026MultiFrame} to improve activity detection. In our model, pilot activities are independent across users and slots, whereas channel states follow mobility-aware Gauss--Markov dynamics. Channel estimates and their error covariances are propagated across slots, including those in which a data-active user sends no pilot, without assuming persistence of pilot activity. The design problem thus concerns pilot length for recursive channel tracking, rather than activity prediction or pilot reassignment. Our earlier work \cite{SoltanizadehRahimian2026Tracking} developed the coordinated quantization-aware joint Kalman filter (Q-JCKF) and Q-DPDAF trackers for mobile high-rate IoT in distributed massive MIMO with low-resolution ADCs, together with the associated channel model, quantization statistics, use-and-then-forget (UatF) rate expressions, and complexity scaling. That work did not optimize pilot length for net spectral efficiency under a processing budget. The present paper retains those tracking and rate models and develops pilot-length-dependent covariance analysis, integer complexity-constrained design, and adaptive reconfiguration.

{\emph{Main Contributions}}: The main contributions are as follows:

\textbf{1)}~The dependence of Q-JCKF tracking-error covariance on pilot length is characterized under fixed per-symbol pilot power and fixed total pilot energy, establishing conditional covariance ordering and a steady-state interpretation in terms of measurement information. For Q-DPDAF, a posterior-concentration bound quantifies the trace gap between the moment-matched and dominant-hypothesis covariances without imposing a pilot-length ordering. \textbf{2)}~Integer pilot-length optimization of net spectral efficiency is formulated under a per-slot filtering-work constraint. For Q-DPDAF, near-balanced grouping is shown to minimize the modeled filtering workload, while a Lambert-$W$ relaxation and exact integer costs provide necessary and exact feasibility characterizations, respectively. \textbf{3)}~An epoch-wise pilot-length adaptation framework is developed that accounts for changes in channel statistics, pilot activity, and processing resources, while incorporating reconfiguration penalties and tracking-moment transfer across pilot regroupings. \textbf{4)}~An exact adjacent-length net-rate test and a sufficient one-crossing condition for low-complexity pilot selection are derived. The latter supports certified logarithmic binary search when it can be certified at low cost, with warm-start search available across successive adaptation epochs and exhaustive search retained otherwise. \textbf{5)}~We characterize pilot-length selection across ADC resolution, pilot power, mobility, pilot activity, user load, and processing budget. Numerical results validate the analytical developments, demonstrate processing-feasible adaptation, assess pilot-power sensitivity, and show that the proposed low-complexity searches reproduce exhaustive decisions over the tested regimes with fewer candidate-rate evaluations.

\section{System Model}

We consider a TDD distributed mMIMO uplink with $L$ geographically separated APs, each with $N$ antennas, and $K$ single-antenna IoT users. The APs connect to a central processing unit (CPU) over an error-free fronthaul. Each slot contains $\tau_p$ pilot symbols followed by $\tau_u$ data symbols, with fixed length $\tau_{\rm sl}=\tau_p+\tau_u$ and payload fraction $\eta_u=1-\tau_p/\tau_{\rm sl}$.  The pilot pool contains $\tau_p$ length-$\tau_p$ sequences $\{\boldsymbol{\phi}_r\}_{r=1}^{\tau_p}$ satisfying $\boldsymbol{\phi}_r^{\mathrm H}\boldsymbol{\phi}_{r'} =\delta_{r,r'}$ and $|[\boldsymbol{\phi}_r]_n|^2=1/\tau_p$. A pilot-active user assigned to sequence $r$ transmits $\sqrt{\tau_p\rho_p}\,\boldsymbol{\phi}_r$, where $\rho_p$ is the per-symbol pilot power normalized by the receiver-noise power and $E_p=\tau_p\rho_p$ is the corresponding normalized pilot energy. Two pilot-power policies are considered: fixed $\rho_p$ and fixed $E_p$; under the latter, $\rho_p=E_p/\tau_p$.  Let $\mathcal P_{\rm feas}\triangleq \{1,\allowbreak{}\ldots,\allowbreak{}\min\{K,\allowbreak{}\tau_{\rm sl}-1\}\}$ denote the admissible pilot lengths. For each $\tau_p\in\mathcal P_{\rm feas}$, the users are assigned to $\tau_p$ nonempty, disjoint groups $\{\mathcal G_r\}_{r=1}^{\tau_p}$; all users in $\mathcal G_r$ share pilot $\boldsymbol{\phi}_r$. Thus, pilot reuse occurs when $K>\tau_p$. With $K_r\triangleq|\mathcal G_r|$, we have $\sum_{r=1}^{\tau_p}K_r=K$. The prescribed near-balanced partition satisfies $K_r\in\{\lfloor K/\tau_p\rfloor,\allowbreak{}\lceil K/\tau_p\rceil\}$, with $K_r=K/\tau_p$ when $K/\tau_p\in\mathbb N$. For each layout, a fixed user ordering is retained across all candidate pilot lengths, and the near-balanced groups are formed as consecutive blocks of this ordering. The user-to-pilot assignment is thus prescribed rather than jointly optimized with $\tau_p$. For user $k$ in slot $t$, let $q_t^{(k)},d_t^{(k)}\in\{0,1\}$ denote pilot and data activity, and define $\mathcal D_t\triangleq\{k:d_t^{(k)}=1\}$. Pilot activities are independent across users and slots, with $\Pr\{q_t^{(k)}=1\}=\lambda_k$, and are statistically independent of data activity. Conditioned on large-scale fading, the activity processes are also independent of the small-scale channels. Channel estimates are propagated across slots even when a user does not transmit a pilot.

The channel from user $k$ to AP $l$ in slot $t$ satisfies $\mathbf g_{l,t}^{(k)} \sim\mathcal{CN}(\mathbf 0,\allowbreak{}\beta_{l,t}^{(k)}\mathbf I_N)$, where $\beta_{l,t}^{(k)}>0$ is the large-scale fading coefficient, assumed known at each tracking update. The initial channel is independent of subsequent innovations. Following the mobility-aware Gauss-Markov model in      \cite{SoltanizadehRahimian2026Tracking},
\begin{inlineequation}
\mathbf g_{l,t}^{(k)}=a_{l,t}^{(k)}\mathbf g_{l,t-1}^{(k)} +\mathbf u_{l,t}^{(k)},
\label{eq:mobility_channel_state} 
\end{inlineequation}
where $a_{l,t}^{(k)}=\rho_t^{(k)} \sqrt{\beta_{l,t}^{(k)}/\beta_{l,t-1}^{(k)}}$ and
$\mathbf u_{l,t}^{(k)}\sim \mathcal{CN}(\mathbf 0,\allowbreak{}\upsilon_{l,t}^{(k)}\mathbf I_N)$, with $\upsilon_{l,t}^{(k)}=\beta_{l,t}^{(k)} (1-|\rho_t^{(k)}|^2)$. The one-slot correlation coefficient $\rho_t^{(k)}$, obtained from the Jakes model, satisfies $|\rho_t^{(k)}|\leq1$. Channels are independent across users and APs; innovations are independent across slots and of past channel states. The recursion preserves $\mathbf g_{l,t}^{(k)}\sim \mathcal{CN}(\mathbf 0,\allowbreak{}\beta_{l,t}^{(k)}\mathbf I_N)$ conditioned on the large-scale fading trajectory. Channels are constant within each slot.

During the pilot phase, AP $l$ receives the unquantized matrix $\mathbf Y_{l,t}^{p}\in\mathbb C^{N\times\tau_p}$ with additive thermal noise $\mathbf W_{l,t}^{p}$, whose entries are independent $\mathcal{CN}(0,1)$ and independent of the channels and of noise at other APs and slots. The $b_l$-bit ADCs are modeled by
$\widetilde{\mathbf Y}_{l,t}^{p}=\alpha_l\mathbf Y_{l,t}^{p} +\mathbf Z_{l,t}^{p}$, where $0<\alpha_l\leq1$ is calibrated for $b_l$ as in \cite{SoltanizadehRahimian2026Tracking,Ma2023FiniteADC}. Under the Gaussian-AQNM surrogate used there, conditioned on pilot activity and large-scale fading, the distortion $\mathbf Z_{l,t}^{p}$ is modeled as proper Gaussian noise, independent of the channel and thermal noise and white across antennas, pilot samples, and APs, with per-entry variance $\alpha_l(1-\alpha_l) [1+\rho_p\sum_{k=1}^{K}q_t^{(k)}\beta_{l,t}^{(k)}]$.  Despreading with $\boldsymbol{\phi}_r^*$ gives $\widetilde{\mathbf y}_{lr,t}^{p}\triangleq \widetilde{\mathbf Y}_{l,t}^{p}\boldsymbol{\phi}_r^*$:
\begin{inlineequation}
\widetilde{\mathbf y}_{lr,t}^{p} =\kappa_l\sum_{k\in\mathcal G_r}q_t^{(k)}\mathbf g_{l,t}^{(k)} +\mathbf n_{lr,t}, \label{eq:despread_expanded}
\end{inlineequation}
where $\kappa_l\triangleq\alpha_l\sqrt{\tau_p\rho_p}$ and $\mathbf n_{lr,t}\triangleq
\alpha_l\mathbf W_{l,t}^{p}\boldsymbol{\phi}_r^* +\mathbf Z_{l,t}^{p} \boldsymbol{\phi}_r^*$. For $\mathbf q_t\triangleq[q_t^{(1)},\allowbreak{} \ldots,\allowbreak{}q_t^{(K)}]^{\mathrm T}$, the effective noise satisfies $\mathbf n_{lr,t} \mid\mathbf q_t\sim \mathcal{CN}(\mathbf 0,\allowbreak{}\sigma_{l,t}^{2}(\mathbf  q_t) \mathbf I_N)$, where
\begin{inlineequation}
\sigma_{l,t}^{2}(\mathbf q_t) =\alpha_l\Big[1+(1-\alpha_l)\rho_p \sum_{k=1}^{K}q_t^{(k)}\beta_{l,t}^{(k)}\Big]. \label{eq:sigma_coord}
\end{inlineequation}
Because quantization precedes despreading, this variance includes received power from all pilot groups. For Q-DPDAF groupwise hypothesis evaluation, the out-of-group loading is replaced by its prior mean $\bar\chi_{l,-r,t}=\sum_{k\notin\mathcal G_r} \lambda_k\beta_{l,t}^{(k)}$; when the access probabilities are unknown, the corresponding estimates from Section~IV-C are used in place of $\lambda_k$. For a fixed partition and $\mathcal G_r=\{k_1,\ldots,k_{K_r}\}$, define $\mathbf q_{r,t}\triangleq [q_t^{(k_1)},\allowbreak{}\ldots,\allowbreak{}q_t^{(k_{K_r})}]^{\mathrm T}$ and $\mathbf x_{lr,t}\triangleq [(\mathbf g_{l,t}^{(k_1)})^{\mathrm T},\allowbreak{}\ldots,\allowbreak{} (\mathbf g_{l,t}^{(k_{K_r})})^{\mathrm T}]^{\mathrm T} \in\mathbb C^{NK_r}$. The groupwise state equation is
\begin{inlineequation}
\mathbf x_{lr,t}=\mathbf A_{lr,t}\mathbf x_{lr,t-1} +\mathbf u_{lr,t}, \label{eq:group_state_transition}
\end{inlineequation}
where $\mathbf A_{lr,t}=\operatorname{blkdiag} (a_{l,t}^{(k_1)}\mathbf I_N,\allowbreak{}\ldots,\allowbreak{}
 a_{l,t}^{(k_{K_r})}\mathbf I_N)$ and $\mathbf u_{lr,t}\sim\mathcal{CN}(\mathbf 0,\allowbreak{} \mathbf Q_{lr,t})$, with $\mathbf Q_{lr,t}=\operatorname{blkdiag} (\upsilon_{l,t}^{(k_1)}\mathbf I_N,\allowbreak{}\ldots,\allowbreak{}  \upsilon_{l,t}^{(k_{K_r})}\mathbf I_N)$. The observation equation is
\begin{inlineequation}
\widetilde{\mathbf y}_{lr,t}^{p} =\mathbf H_{lr}(\mathbf q_{r,t})\mathbf x_{lr,t} +\mathbf n_{lr,t}, \label{eq:group_state_observation}
\end{inlineequation}
where $\mathbf H_{lr}(\mathbf q_{r,t}) =\kappa_l(\mathbf q_{r,t}^{\mathrm T} \otimes \mathbf I_N)$. When the partition changes between adaptation epochs, tracking moments are transferred as described in Section~IV-C. The Q-JCKF and Q-DPDAF updates and the quantized data-phase UatF rate expressions follow \cite{SoltanizadehRahimian2026Tracking}. 

\section{Pilot-Length Dependence of Tracking-Error Covariance}

We first study covariance dependence on pilot length for a fixed pilot group, followed by balanced regrouping under two pilot-power policies. Unknown pilot activity is addressed in Section~III-D.

\subsection{Coordinated Tracking With a Fixed Pilot Group}

Consider AP $l$ and group $\mathcal G_r$ in slot $t$, with the full pilot-activity vector $\mathbf q_t$ known to the coordinated tracker. To isolate pilot-length effects, we hold the user-to-pilot assignment, activity realization, predicted covariance, channel statistics, ADC gain $\alpha_l$, and per-symbol pilot power $\rho_p>0$ fixed. This local benchmark keeps $\mathcal G_r$ and $\mathbf q_{r,t}$ fixed as $\tau_p$ varies and therefore does not apply the system-wide regrouping rule of Section~II. For constant-modulus pilots, the aggregate loading $B_{l,t}^{p}\triangleq\sum_{k=1}^{K}q_t^{(k)}\beta_{l,t}^{(k)}$ 
and despread noise variance $\sigma_{l,t}^{2}(\mathbf q_t)=\alpha_l [1+(1-\alpha_l) \rho_p B_{l,t}^{p}]$ are independent of $\tau_p$. Under the Gaussian-AQNM model of Section~II, let $\mathbf P_{lr}^{-}\succ\mathbf0$ be the predicted error covariance, with the slot index suppressed, and set $\mathbf q= \mathbf q_{r,t}$ and $\mathbf U_{\mathbf q}=(\mathbf q\mathbf q^{\mathrm T})\otimes \mathbf I_N \succeq\mathbf0$. The conditional covariance update is
\begin{equation}
\mathbf P_{lr}^{+}(\tau_p)= \left[(\mathbf P_{lr}^{-})^{-1}+ \xi_{l,t}(\tau_p)\mathbf U_{\mathbf q}\right]^{-1}, \label{eq:info_tau} 
\end{equation}
where $\xi_{l,t}(\tau_p)\triangleq\kappa_l^2/ \sigma_{l,t}^{2}(\mathbf q_t)= \tau_p\zeta_{l,t}$ and $\zeta_{l,t}\triangleq\alpha_l\rho_p/ [1+(1-\alpha_l)\rho_p B_{l,t}^{p}]$. Since $0<\zeta_{l,t}\leq\rho_p$, with equality for ideal ADCs, quantization reduces the information per pilot symbol. Treating $\tau_p$ as continuous with the other quantities fixed, differentiation of \eqref{eq:info_tau} gives $\frac{\partial\mathbf P_{lr}^{+}}{\partial\tau_p} =-\zeta_{l,t}\mathbf P_{lr}^{+}\mathbf U_{\mathbf q} \mathbf P_{lr}^{+}\preceq\mathbf0$. Thus, $\mathbf P_{lr}^{+}(\tau_p^{(2)})\preceq \mathbf P_{lr}^{+}(\tau_p^{(1)})$ for $\tau_p^{(2)}\geq\tau_p^{(1)}$ under the matched assignment. Moreover, $\partial\tr(\mathbf P_{lr}^{+})/\partial\tau_p =-\zeta_{l,t}\| (\mathbf q^{\mathrm T}\otimes\mathbf I_N) \mathbf P_{lr}^{+}\|_{\rm F}^{2}\leq0$, with strict decrease for $\mathbf q\neq\mathbf0$ and no update for $\mathbf q=\mathbf0$. Under the spatially isotropic state model of Section~II, a Kronecker-form covariance is preserved by prediction and update; hence, $\mathbf P_{lr}^{\pm} =\overline{\mathbf P}_{lr}^{\pm}\otimes\mathbf I_N$. Consequently, $\partial\overline{\mathbf P}_{lr}^{+}/\partial\tau_p =-\zeta_{l,t}\overline{\mathbf P}_{lr}^{+} \mathbf q\mathbf q^{\mathrm T}\overline{\mathbf P}_{lr}^{+}$ and $\partial[\overline{\mathbf P}_{lr}^{+}]_{jj}/\partial\tau_p =-\zeta_{l,t}| [\overline{\mathbf P}_{lr}^{+}\mathbf q]_j|^2 \leq0$. The inequality is strict when
$[\overline{\mathbf P}_{lr}^{+}\mathbf q]_j\neq0$; hence, an inactive user can benefit from error correlations with active co-pilot users. The ordering also holds recursively for a common initial covariance, activity sequence, pilot assignment, channel dynamics, and hardware parameters: $\mathbf P_2^{-}\preceq\mathbf P_1^{-}$ and $\xi_2\geq\xi_1$ imply $\mathbf P_2^{+}\preceq\mathbf P_1^{+}$, and the common prediction step preserves the order. It does not directly cover regrouping or imply an ordering of net UatF rates, which also depend on payload overhead, pilot reuse, coherent interference, and quantization.

\subsection{Balanced Pilot Groups and Pilot-Power Policies}

\subsubsection{Fixed Per-Symbol Pilot Power}
Consider a matched one-slot benchmark in which all $K$ users send pilots and the groups are balanced: $K_r=K/\tau_p\in\mathbb N$ and $\mathbf q_{r,t}=\mathbf1_{K_r}$. The pilot assignment may change with $\tau_p$, while fading statistics, ADC gains, and
$\rho_p>0$ remain fixed. Suppressing the slot index, $B_l^p=\sum_{k=1}^{K}\beta_l^{(k)}$ is independent of the assignment, giving
\begin{inlineequation}
\xi_l(\tau_p)=\tau_p\zeta_l,\qquad \zeta_l\triangleq\frac{\alpha_l\rho_p}
{1+(1-\alpha_l)\rho_p B_l^p}>0. \label{eq:balanced_information}
\end{inlineequation}
Assume $\overline{\mathbf P}_{lr}^{-}=p_l^{-}\mathbf I_{K_r}$, where $p_l^{-}>0$ is shared by users, groups, and compared lengths at AP $l$, but may differ across APs. This one-step assumption excludes cross-user prediction-error correlations. The matrix inversion lemma applied to \eqref{eq:info_tau} gives 
\begin{equation}
\overline{\mathbf P}_{lr}^{+}=p_l^{-}\mathbf I_{K_r} -\frac{\xi_l(p_l^{-})^2}{1+\xi_l K_r p_l^{-}} \mathbf1_{K_r}\mathbf1_{K_r}^{\mathrm T}, \label{eq:balanced_cov_update}
\end{equation}
and, since $\xi_l K_r=\zeta_l K$, the per-user, per-antenna posterior variance is $
\overline p_l^{+}(\tau_p)=p_l^{-} -\frac{\zeta_l\tau_p(p_l^{-})^2} {1+\zeta_l Kp_l^{-}}$. Its algebraic extension is affine, with slope $-\zeta_l(p_l^{-})^2/(1+\zeta_l Kp_l^{-})<0$. Thus, the variance decreases strictly over admissible balanced lengths. The mode parallel to $\mathbf1_{K_r}$ has posterior variance $p_{l,\parallel}^{+}=p_l^{-}/(1+\zeta_l Kp_l^{-})$, independent of $\tau_p$; the other $K_r-1$ modes retain variance $p_l^{-}$. Hence, longer pilots reduce the fraction of unobserved modes. For co-pilot users $i\neq j$, $|[\overline{\mathbf P}_{lr}^{+}]_{ij}|$ increases with $\tau_p$ for pairs that remain grouped, so decreasing estimation error does not imply monotonic coherent-interference reduction. To compare groupings of different sizes, define the network-average per-user, per-antenna error variance
\begin{inlineequation}
\mathcal E_{\rm cov}(\tau_p)\triangleq\frac{1}{LK} \sum_{l=1}^{L} \sum_{r=1}^{\tau_p} \tr(\overline{\mathbf P}_{lr}^{+}). \label{eq:balanced_network_error}
\end{inlineequation}

Under the matched benchmark, $\mathcal E_{\rm cov}(\tau_p)= L^{-1}\sum_{l=1}^{L}\overline p_l^{+}(\tau_p)$ decreases strictly with $\tau_p$, even for AP-dependent ADC gains, fading loads, and predicted variances held fixed across candidate lengths. Let $\mathcal P_{\rm feas}$ be the admissible integer lengths in Section~II and define $\mathcal P_{\rm bal}\triangleq \{\tau_p\in\mathcal P_{\rm feas}:K/\tau_p\in\mathbb N\}$. For nonempty $\mathcal P_{\rm bal}$,
\begin{inlineequation}
\tau_{p,\rm cov}^{\star} =\arg\min_{\tau_p\in\mathcal P_{\rm bal}} \mathcal E_{\rm cov}(\tau_p)=\max\mathcal P_{\rm bal}. \label{eq:balanced_covariance_optimum}
\end{inlineequation}
If $\tau_p=K$ is admissible, reuse disappears and $\overline p_l^{+}(K)=p_l^{-}/(1+\zeta_l Kp_l^{-})$. The result concerns matched, all-active one-step covariances over $\mathcal P_{\rm bal}$, not all near-balanced lengths or recursive tracking histories.

\subsubsection{Fixed Total Pilot Energy}
Now fix $E_p=\tau_p\rho_p>0$. For the fixed-group comparison of Section~III-A, hold the activity realization, predicted covariance, fading, and ADC gain fixed. With time indices suppressed, $B_l^p$ is fixed, $\kappa_l^2=\alpha_l^2E_p$, and $\sigma_l^2(\tau_p)
=\alpha_l[1+(1-\alpha_l)E_pB_l^p/\tau_p]$. Hence, the observation gain is constant, while signal-dependent quantization distortion decreases when $\alpha_l<1$ and $B_l^p>0$. The measurement information is
\begin{inlineequation}
\xi_l(\tau_p)=\frac{\alpha_lE_p\tau_p} {\tau_p+(1-\alpha_l)E_pB_l^p}. \label{eq:fixed_energy_xi}
\end{inlineequation}
Let $d_l\triangleq(1-\alpha_l)E_pB_l^p\geq0$. Then $d\xi_l/d\tau_p =\alpha_lE_pd_l/ (\tau_p+d_l)^2\geq0$. For $d_l>0$, $\xi_l$ increases strictly and concavely toward $\alpha_lE_p$ in the continuous extension; for $d_l=0$, it is constant, with $\xi_l=E_p$ for ideal ADCs. From \eqref{eq:info_tau}, $\partial\mathbf P_{lr}^{+}/\partial\tau_p =-(d\xi_l/d\tau_p)\mathbf P_{lr}^{+}\mathbf U_{\mathbf q} \mathbf P_{lr}^{+} \preceq\mathbf0$. Its trace decreases strictly when $d_l>0$ and $\mathbf q\neq\mathbf0$, and is independent of $\tau_p$ if either condition fails.

For all-active balanced groups with $K_r=K/\tau_p$ and the same isotropic predicted covariances, $B_l^p=\sum_{k=1}^{K}\beta_l^{(k)}$ is independent of pilot assignment. Combining \eqref{eq:balanced_cov_update} and \eqref{eq:fixed_energy_xi} gives
\begin{inlineequation}
\overline p_l^{+}(\tau_p)=p_l^{-} -\frac{\alpha_lE_p\tau_p(p_l^{-})^2} {\tau_p+d_l+\alpha_lE_pKp_l^{-}}. \label{eq:fixed_energy_balanced}
\end{inlineequation}
Thus, longer pilots reduce co-pilot group size and, with nonideal ADCs, signal-dependent quantization distortion. With $c_l\triangleq d_l+\alpha_lE_pKp_l^{-}>0$, the continuous extension satisfies 
\begin{align}
\frac{d\overline p_l^{+}}{d\tau_p} &=-\frac{\alpha_lE_p(p_l^{-})^2c_l} {(\tau_p+c_l)^2}<0, \label{eq:fixed_energy_balanced_derivative}\\
\frac{d^2\overline p_l^{+}}{d\tau_p^2} &=\frac{2\alpha_lE_p(p_l^{-})^2c_l} {(\tau_p+c_l)^3}>0. \label{eq:fixed_energy_balanced_second}
\end{align}
The variance thus decreases with diminishing gains. Even for ideal ADCs ($d_l=0$), the decrease remains strict through reduced pilot reuse, although measurement energy is unchanged. The network-average variance in \eqref{eq:balanced_network_error} thus decreases strictly under either power policy, with the covariance-only optimum in \eqref{eq:balanced_covariance_optimum} for the matched all-active balanced benchmark. The decrease is affine under fixed per-symbol power and exhibits diminishing returns under fixed energy. These conclusions do not extend directly to arbitrary recursive tracking with regrouping or intermittent activity, and the covariance-minimizing length need not maximize net spectral efficiency.

\subsection{Steady-State Scalar Interpretation}

Consider a scalar invariant mode of the fixed-group Q-JCKF for which the state transition, process noise, measurement operator, and initial covariance are decoupled from the remaining modes. Let $p_t^{-}$ and $p_t$ denote its predicted and posterior error variances, respectively. For fixed pilot activity and time-invariant modal parameters, $p_t^{-}=|a|^2p_{t-1}+\upsilon$ and $p_t=p_t^{-}/(1+\xi p_t^{-})$, where $a\in\mathbb C$, $\upsilon\geq0$, and $\xi\geq0$. For the observed user-space direction
$\mathbf q/\|\mathbf q\|_2$, with fixed $\mathbf q\neq\mathbf0$, the effective modal information is $\xi=\xi_{\rm mode}=c_{\rm mode}\xi_l$, where $c_{\rm mode}\triangleq\|\mathbf q\|_2^2$. Thus, $c_{\rm mode}=K_r$ for an all-active group. At steady state, $p_t=p_{t-1}=p_\infty$, giving $p_\infty= \frac{|a|^2p_\infty+\upsilon} {1+\xi(|a|^2p_\infty+\upsilon)}$. Equivalently, $\xi|a|^2p_\infty^2+b(\xi)p_\infty-\upsilon=0$, where $b(\xi)\triangleq1-|a|^2+\xi\upsilon$. For $\xi>0$ and $\upsilon>0$, the unique positive solution is $
p_\infty(\xi)= \frac{2\upsilon} {b(\xi)+\sqrt{b^2(\xi)+4\xi|a|^2\upsilon}}$. Implicit differentiation gives
\begin{inlineequation} 
\frac{dp_\infty}{d\xi} =-\frac{p_\infty(|a|^2p_\infty+\upsilon)} {\sqrt{b^2(\xi)+4\xi|a|^2\upsilon}}<0. \label{eq:ss_information_derivative}
\end{inlineequation}
Hence, the steady-state variance decreases strictly with measurement information under these conditions. For $\xi=0$, the recursion reduces to $p_t=|a|^2p_{t-1}+\upsilon$. For $\xi=0$ and $\upsilon>0$, a finite steady state exists  iff $|a|<1$, in which case $p_\infty(0)=\upsilon/(1-|a|^2)$. Under constant large-scale fading, $a=\rho$ and
$\upsilon=\beta(1-|\rho|^2)$, giving $p_\infty(0)=\beta$ for $|\rho|<1$. For $|\rho|=1$,
$\upsilon=0$ and the unobserved variance remains at its initial value. Moreover, $p_\infty(\xi)\to0$ as $\xi\to\infty$ for $\upsilon>0$. For a fixed activity direction and invariant modal dynamics, $\xi_{\rm mode}(\tau_p)=c_{\rm mode}\xi_l(\tau_p)$, yielding $\frac{dp_\infty}{d\tau_p} =\frac{dp_\infty}{d\xi_{\rm mode}} c_{\rm mode}\frac{d\xi_l}{d\tau_p}$. With fixed per-symbol pilot power, $d\xi_l/d\tau_p>0$ by Section~III-A, so $dp_\infty/d\tau_p<0$ for $\upsilon>0$. With fixed pilot energy, \eqref{eq:fixed_energy_xi} gives $d\xi_l/d\tau_p\geq0$, with strict inequality for $d_l>0$. Thus, the steady-state variance decreases strictly when $d_l>0$ and $\upsilon>0$, but is independent of $\tau_p$ for $d_l=0$ under the fixed-mode comparison. These results do not directly extend to pilot regrouping, which changes the state dimension and modal structure. For all-active balanced groups under fixed per-symbol power, $\xi_{\rm mode}=\xi_lK_r=\zeta_lK$ is independent of $\tau_p$. Under the matched one-step isotropic benchmark of Section~III-B, the observed-mode variance is thus unchanged, while the average per-user variance decreases as the fraction of unobserved modes falls. This scalar analysis does not establish covariance ordering under general channel dynamics or pilot activity, nor does it characterize the Q-DPDAF mixture covariance.

\subsection{Extension to Uncoordinated Access}

For Q-DPDAF, each activity hypothesis induces a conditional Gaussian-AQNM Kalman update, whereas the final moment-matched covariance also depends on the posterior hypothesis weights and conditional means. For group $\mathcal G_r=\{k_1,\ldots,k_{K_r}\}$ at AP $l$ in slot $t$, let $\mathbf q\in\mathcal Q_r\triangleq\{0,1\}^{K_r}$ denote a candidate activity vector. Using the prior-mean out-of-group loading $\bar\chi_{l,-r,t}$ from Section~II, define $\widehat B_{lr,t}^{p}(\mathbf q) \triangleq\sum_{j=1}^{K_r} q_j\beta_{l,t}^{(k_j)}+\bar\chi_{l,-r,t}$ and $\widehat\sigma_{lr,t}^{2}(\mathbf q) =\alpha_l[1+(1-\alpha_l)\rho_p \widehat B_{lr,t}^{p}(\mathbf q)]$. The conditional measurement-information coefficient is
\begin{inlineequation}
\xi_{lr,t}^{\rm D}(\mathbf q;\tau_p) =\frac{\kappa_l^2}{\widehat\sigma_{lr,t}^{2}(\mathbf q)} =\frac{\alpha_l\tau_p\rho_p} {1+(1-\alpha_l)\rho_p \widehat B_{lr,t}^{p}(\mathbf q)}. \label{eq:dpdaf_tau_xi}
\end{inlineequation}

For the fixed-group comparison, hold the activity hypothesis, predicted covariance, channel statistics, and out-of-group loading fixed. Under fixed per-symbol pilot power, $\xi_{lr,t}^{\rm D}=\tau_p\zeta_{lr,t}^{\rm D}$, where $\zeta_{lr,t}^{\rm D}(\mathbf q) \triangleq\alpha_l\rho_p/ [1+(1-\alpha_l)\rho_p \widehat B_{lr,t}^{p}(\mathbf q)]>0$.
Thus, $\partial\xi_{lr,t}^{\rm D}/\partial\tau_p =\zeta_{lr,t}^{\rm D}(\mathbf q)>0$. Under fixed pilot energy, let $d_{lr,t}^{\rm D}(\mathbf q) \triangleq(1-\alpha_l)E_p \widehat B_{lr,t}^{p}(\mathbf q)\geq0$. Then $\xi_{lr,t}^{\rm D} =\alpha_lE_p\tau_p/
[\tau_p+d_{lr,t}^{\rm D}(\mathbf q)]$, with $ \frac{\partial\xi_{lr,t}^{\rm D}}{\partial\tau_p} =\frac{\alpha_lE_pd_{lr,t}^{\rm D}(\mathbf q)} {[\tau_p+d_{lr,t}^{\rm D}(\mathbf q)]^2} \geq0$. Equality holds for $d_{lr,t}^{\rm D}(\mathbf q)=0$, including ideal ADCs. Under either policy, the conditional covariance satisfies $\partial\mathbf P^+/\partial\tau_p =-(\partial\xi^{\rm D}/\partial\tau_p) \mathbf P^+\mathbf U_{\mathbf q}\mathbf P^{+} \preceq\mathbf0$. Its trace decreases strictly when $\mathbf q\neq\mathbf0$ and $\partial\xi^{\rm D}/\partial\tau_p>0$.

Let $\omega_{r,t}(\mathbf q)$ denote the normalized posterior hypothesis weight shared across APs, and define  $\mathbf m_{lr,t}^{\mathrm{MM},+} \triangleq \sum_{\mathbf q\in\mathcal Q_r} \omega_{r,t}(\mathbf q)\mathbf m_{lr,t}^{+}(\mathbf q)$  and $\boldsymbol{\Delta}_{lr,t}(\mathbf q) \triangleq \mathbf m_{lr,t}^{+}(\mathbf q) -\mathbf m_{lr,t}^{\mathrm{MM},+}$. The AP-local moment-matched covariance is 
\begin{equation}
\mathbf P_{lr,t}^{\mathrm{MM},+} =\sum_{\mathbf q\in\mathcal Q_r} \omega_{r,t}(\mathbf q) \big[\mathbf P_{lr,t}^{+}(\mathbf q)+\boldsymbol{\Delta}_{lr,t}(\mathbf q) \boldsymbol{\Delta}_{lr,t}^{\mathrm H}(\mathbf q)\big]. \label{eq:dpdaf_moment_matched_cov}
\end{equation}

Because the posterior weights and conditional means depend on $\tau_p$, conditional covariance ordering does not generally extend to the mixture. To quantify the gap from the dominant hypothesis, let $\mathbf q^\star\in\arg\max_{\mathbf q\in\mathcal Q_r} \omega_{r,t}(\mathbf q)$ and $\varepsilon_{r,t} \triangleq1-\omega_{r,t}(\mathbf q^\star)$. Suppressing fixed indices in the conditional moments, define  $\mathcal D_{P,lr,t} \triangleq\max_{\mathbf q\in\mathcal Q_r} \big|\operatorname{tr} \mathbf P^+(\mathbf q) -\operatorname{tr}\mathbf P^+(\mathbf q^\star)\big|$ and $\mathcal D_{m,lr,t} \triangleq\max_{\mathbf q,\mathbf q'\in\mathcal Q_r} \|\mathbf m^+(\mathbf q) -\mathbf m^+(\mathbf q')\|_2$.

\begin{lemma}\label{lem:dpdaf_tau_bound}
The AP-local Q-DPDAF moment-matched covariance satisfies \begin{equation}
\begin{aligned}
&\big|\operatorname{tr}(\mathbf P_{lr,t}^{\mathrm{MM},+}) -\operatorname{tr}(\mathbf P_{lr,t}^{+}(\mathbf q^\star)) \big|\\
&\quad\leq \varepsilon_{r,t}\mathcal D_{P,lr,t} +\Big(\varepsilon_{r,t} -\frac{\varepsilon_{r,t}^2}{2}\Big) \mathcal D_{m,lr,t}^2. \end{aligned}
\label{eq:dpdaf_tau_bound}
\end{equation}
\end{lemma}

\begin{IEEEproof}
Let $\omega_{\mathbf q}\triangleq\omega_{r,t}(\mathbf q)$. The weighted conditional-covariance trace differs from that of $\mathbf q^\star$ by at most $\varepsilon_{r,t}\mathcal D_{P,lr,t}$. By the weighted-variance identity, the between-hypothesis trace is bounded by $\mathcal D_{m,lr,t}^2 (1-\sum_{\mathbf q}\omega_{\mathbf q}^2)/2$. Since $\sum_{\mathbf q}\omega_{\mathbf q}^2 \geq(1-\varepsilon_{r,t})^2$, this term is at most $(\varepsilon_{r,t}-\varepsilon_{r,t}^2/2)
\mathcal D_{m,lr,t}^2$. Combining the bounds proves the result.
\end{IEEEproof}

If $\mathcal D_{P,lr,t}$ and $\mathcal D_{m,lr,t}$ remain bounded as $\varepsilon_{r,t}\to0$, Lemma~\ref{lem:dpdaf_tau_bound} gives a trace gap of $\mathcal O(\varepsilon_{r,t})$. However, this bound does not imply that $\varepsilon_{r,t}$ decreases with pilot length: regrouping changes the hypothesis space and predicted statistics, while posterior weights depend on random observations. A concentrated posterior also need not identify the true activity vector. Even if $\mathbf q^\star$ matches the true group activity and its posterior weight approaches one, covariance agreement with the corresponding Q-JCKF update additionally requires matching the predicted covariance and effective noise variance. In particular,
$\widehat\sigma_{lr,t}^2(\mathbf q^\star) =\sigma_{l,t}^2(\mathbf q_t)$ is required. For $\alpha_l<1$ and $\rho_p>0$, this requires $\bar\chi_{l,-r,t} =\sum_{k\notin\mathcal G_r} q_t^{(k)}\beta_{l,t}^{(k)}$, which the prior-mean approximation does not guarantee. Thus, for a fixed pilot group and activity hypothesis with matched predicted statistics and out-of-group loading, the Q-DPDAF conditional covariance is nonincreasing with pilot length. No general ordering, however, holds for the moment-matched covariance. Consequently, the coordinated covariance-only optimum does not directly apply to Q-DPDAF; net-rate design must also account for pilot reuse, activity uncertainty, filtering complexity, and payload overhead.

\section{Net-Rate and Complexity-Aware Pilot-Length Design}

We now incorporate pilot overhead and reuse into the pilot-length objective. At a fixed operating point, define the mean prelog-free sum UatF spectral efficiency, averaged over the slot-level channel, activity, and observation randomness, as $\Rphy(\tau_p) \triangleq\mathbb E\!\Big[ \sum_{k\in\mathcal D_t}\log_2\!\big( 1+ \mathrm{SINR}_{t}^{(k)} (\tau_p)\big)\Big]$, where $\mathcal D_t$ contains the data-active users and $\mathrm{SINR}_{t}^{(k)}(\tau_p)$ is the tracker-specific UatF effective SINR. The sum inside the expectation is the slot-level prelog-free rate used in Section~IV-C. We omit the tracker superscript unless needed.

\subsection{Net-Rate Design and Discrete Optimization}

Using the payload fraction in Section~II, the net sum spectral efficiency is
\begin{inlineequation}
\Rnet(\tau_p)=\big(1-\frac{\tau_p}{\tau_{\rm sl}}\big) \Rphy(\tau_p).
\label{eq:netrate}
\end{inlineequation}
The prelog captures pilot overhead; $\Rphy$ accounts for tracking, pilot reuse, activity uncertainty, interference, and quantization. For a positive, differentiable continuous extension of $\Rphy(\tau_p)$ on $0<\tau_p<\tau_{\rm sl}$, an interior stationary point of \eqref{eq:netrate} satisfies
\begin{inlineequation}
\frac{\Rphy'(\tau_p)}{\Rphy(\tau_p)} =\frac{1}{\tau_{\rm sl}-\tau_p}. \label{eq:pilot_opt_condition}
\end{inlineequation}
Thus, the local sign of the net-rate slope is determined by whether the relative physical-layer gain exceeds the relative payload loss. This continuous condition does not determine the global optimum on the integer pilot-length set. The design is discrete: each admissible length induces a prescribed balanced or near-balanced partition and, for Q-DPDAF, a corresponding activity-hypothesis space. Hence, no 
smoothness or unimodality is assumed across the integer candidates. Over $\mathcal P_{\rm feas}$ from Section~II, the design without a complexity constraint is
\begin{inlineequation}
\tau_p^{\star,\rm net}\in \arg\max_{\tau_p\in\mathcal P_{\rm feas}}\Rnet(\tau_p). \label{eq:netrate_discrete_optimum}
\end{inlineequation}
The optimization is performed separately for Q-JCKF and Q-DPDAF. Regrouping changes estimation statistics and reuse interference, and also posterior activity uncertainty for Q-DPDAF; Section~III thus does not order their rate-optimal lengths. Each comparison fixes either per-symbol pilot power $\rho_p$ or total pilot energy $E_p=\tau_p\rho_p$; the optima may differ between policies.

\subsection{Complexity-Aware Pilot-Length Design}
\label{subsec:complexity_aware_design}

The unpruned Q-DPDAF in \cite{SoltanizadehRahimian2026Tracking} evaluates $2^{K_r}$
activity-conditioned updates for a group of $K_r$ users. With an $N$-dimensional innovation, we model the aggregate filtering work across all APs per slot as
\begin{equation}
\mathcal C_{\rm D}(\mathbf K)=c_{\rm D}LN^3 \sum_{r=1}^{\tau_p}2^{K_r}K_r^2,
\label{eq:dpdaf_complexity_general} 
\end{equation}
where $\mathbf K=(K_1,\ldots,K_{\tau_p})$, $\sum_rK_r=K$, and $c_{\rm D}>0$ is constant across candidates. This leading-order workload proxy excludes pilot preprocessing, fronthaul, and reconfiguration; it is neither an exact operation count nor an execution-latency model.

\begin{proposition}\label{prop:balanced_complexity}
For fixed $K$ and $1\leq\tau_p\leq K$, near-balanced groups minimize \eqref{eq:dpdaf_complexity_general}. Let $m_\tau\triangleq\lfloor K/\tau_p\rfloor$ and
$s_\tau\triangleq K-\tau_pm_\tau$. Then $s_\tau$ groups contain $m_\tau+1$ users and $\tau_p-s_\tau$ groups contain $m_\tau$ users. The minimum cost is
\begin{equation}
\begin{aligned}
\mathcal C_{\rm D}^{\rm bal}(\tau_p)=c_{\rm D}LN^3\big[ &(\tau_p-s_\tau)2^{m_\tau}m_\tau^2\\ 
&+s_\tau2^{m_\tau+1}(m_\tau+1)^2\big]. \end{aligned}
\label{eq:dpdaf_complexity_near_balanced}
\end{equation}
This minimum decreases strictly between consecutive integer lengths $\tau_p<K$.
\end{proposition}

\begin{IEEEproof}
Let $f(x)=2^x x^2$. Since $f''(x)=2^x[(\ln2)^2x^2+4(\ln2)x+2]>0$ for $x\geq0$, $f$ is strictly convex. Thus, if $K_i\geq K_j+2$, replacing $(K_i,K_j)$ by $(K_i-1,K_j+1)$ strictly decreases $f(K_i)+f(K_j)$; repeated balancing yields the near-balanced partition. For $\tau_p<K$, splitting a group of size at least two also strictly reduces the minimum cost because $f(a+b)>f(a)+f(b)$ for $a,b>0$. 
\end{IEEEproof}

This partition minimizes the modeled workload, not necessarily the net rate; user-to-pilot assignments remain prescribed. For the subsequent analysis, define the continuous equal-group relaxation $\overline{\mathcal C}_{\rm D}(\tau_p) \triangleq A_{\rm D}\frac{2^{K/\tau_p}}{\tau_p},\allowbreak{} \qquad A_{\rm D}\triangleq c_{\rm D}LN^3K^2$. It coincides with \eqref{eq:dpdaf_complexity_near_balanced} whenever $K/\tau_p\in\mathbb N$; otherwise, it is not the exact near-balanced integer cost.

\begin{proposition}\label{prop:complexity_tau_monotonicity}
The continuous equal-group relaxation $\overline{\mathcal C}_{\rm D}(\tau_p)$ is strictly decreasing and strictly convex for $\tau_p>0$.
\end{proposition}

\begin{IEEEproof}
With $a\triangleq K\ln2$ and $\overline{\mathcal C}_{\rm D} =A_{\rm D}e^{a/\tau_p}/\tau_p$, it follows that $\frac{d\overline{\mathcal C}_{\rm D}}{d\tau_p} =-\overline{\mathcal C}_{\rm D}\big(\frac1{\tau_p} +\frac a{\tau_p^2}\big)<0$ and $\frac{d^2\overline{\mathcal C}_{\rm D}}{d\tau_p^2} =\overline{\mathcal C}_{\rm D}
\big(\frac2{\tau_p^2}+\frac{4a}{\tau_p^3} +\frac{a^2}{\tau_p^4}\big)>0$.
\end{IEEEproof}

The Kronecker-reduced Q-JCKF workload instead has polynomial scaling $\overline{\mathcal C}_{\rm C}(\tau_p) =c_{\rm C}L\big(\frac{K^2}{\tau_p}+NK\big)$. This equal-group expression is decreasing and convex. For near-balanced groups, replace $K^2/\tau_p$ by $(\tau_p-s_\tau)m_\tau^2+s_\tau(m_\tau+1)^2$. The coefficients $c_{\rm C}$ and $c_{\rm D}$ are implementation-dependent. Hypothesis count and filtering work are distinct. For equal groups, $\overline{\mathcal H}_{\rm D}(\tau_p)
=\tau_p2^{K/\tau_p}$ changes monotonicity at $\tau_p=K\ln2$. For integer near-balanced groups, $\mathcal H_{\rm D}^{\rm bal}(\tau_p) = (\tau_p-s_\tau)2^{m_\tau} +s_\tau2^{m_\tau+1}$, which is nonincreasing on $1\leq\tau_p\leq K$ and equals $2K$ for $\tau_p\geq\lceil K/2\rceil$. Unlike \eqref{eq:dpdaf_complexity_general}, it excludes the $K_r^2$ per-hypothesis filtering factor. For a per-slot budget $\mathcal C_{\max}>0$ on the aggregate filtering workload across APs, the Q-DPDAF design is
\begin{equation}
\begin{aligned}
\tau_{p,\rm CA}^{\star}\in \arg\max_{\tau_p\in\mathcal P_{\rm feas}}\quad &\Rnet^{\rm D}(\tau_p)\\
\mathrm{s.t.}\quad &\mathcal C_{\rm D}^{\rm bal}(\tau_p) \leq\mathcal C_{\max}.
\end{aligned} \label{eq:complexity_aware_pilot_design}
\end{equation}
The prescribed partition determines the rate using the Q-DPDAF UatF expressions of
\cite{SoltanizadehRahimian2026Tracking}. The budget is a hard constraint on the modeled workload, not a rate penalty or a latency guarantee.

\begin{proposition}\label{prop:complexity_threshold}
For the continuous equal-group relaxation and $\mathcal C_{\max}>0$, $\overline{\mathcal C}_{\rm D}(\tau_p)\leq\mathcal C_{\max}$ if and only if $\tau_p\geq\bar\tau_{p,C}$, where  $\bar\tau_{p,C}=\frac{K\ln2}{ W_0\!\big( \frac{(\ln2)\mathcal C_{\max}}{c_{\rm D}LN^3K} \big)}$.  Here, $W_0$ denotes the principal Lambert-$W$ branch.
\end{proposition}

\begin{IEEEproof}
With $a=K\ln2$ and $x=a/\tau_p$, setting $\overline{\mathcal C}_{\rm D}=\mathcal C_{\max}$ gives $xe^x=a\mathcal C_{\max}/A_{\rm D}$. Inversion with $W_0$ and
Proposition~\ref{prop:complexity_tau_monotonicity} yield the threshold and inequality.
\end{IEEEproof}

Jensen's inequality gives $\mathcal C_{\rm D}^{\rm bal}(\tau_p) \geq\overline{\mathcal C}_{\rm D}(\tau_p)$, with equality precisely when $K/\tau_p\in\mathbb N$. Thus, the Lambert-$W$ threshold is necessary, but not generally sufficient, for integer feasibility.
Using the exact cost in \eqref{eq:dpdaf_complexity_near_balanced}, define, when feasible,
\begin{inlineequation}
\tau_{p,C}\triangleq\min\!\big\{ \tau_p\in\mathcal P_{\rm feas}: \mathcal C_{\rm D}^{\rm bal}(\tau_p) \leq\mathcal C_{\max}\big\}. \label{eq:discrete_complexity_threshold}
\end{inlineequation}
By Proposition~\ref{prop:balanced_complexity}, the
feasible set is
$\mathcal P_C=\{\tau_p\in\mathcal P_{\rm feas}: \tau_p\geq\tau_{p,C}\}$, and
\eqref{eq:complexity_aware_pilot_design} reduces to
\begin{inlineequation}
\tau_{p,\rm CA}^{\star}\in \arg\max_{\tau_p\in\mathcal P_C}\Rnet^{\rm D}(\tau_p). \label{eq:complexity_aware_discrete_optimum}
\end{inlineequation}
The budget is inactive if $\mathcal C_{\max}\geq \mathcal C_{\rm D}^{\rm bal}(\min\mathcal P_{\rm feas})$, and infeasible if $\mathcal C_{\max}< \mathcal C_{\rm D}^{\rm bal}(\max\mathcal P_{\rm feas})$.

\begin{corollary}\label{cor:budget_monotonicity} 
Fix the operating point, pilot-assignment rule, and $\Rnet^{\rm D}(\tau_p)$. For feasible budgets $\mathcal C_{\max,1}<\mathcal C_{\max,2}$, $\tau_{p,C}(\mathcal C_{\max,1})
\geq\tau_{p,C}(\mathcal C_{\max,2})$. If ties in \eqref{eq:complexity_aware_discrete_optimum} are broken in favor of the largest maximizer, then $\tau_{p,\rm CA}^{\star}(\mathcal C_{\max,1}) \geq\tau_{p,\rm CA}^{\star}(\mathcal C_{\max,2})$.
\end{corollary}

Tightening the budget removes only shorter candidates while leaving the rate objective unchanged; hence, the selected pilot length cannot decrease. The constrained optimum may differ from both the covariance-only and unconstrained rate optima. Storing full Q-DPDAF covariances for all hypotheses requires $\mathcal O(LN^2\sum_r2^{K_r}K_r^2)$ memory; under this model, a memory budget imposes a similar lower pilot-length threshold. By contrast, exchanging one likelihood scalar per AP and hypothesis scales as $\mathcal O(L\sum_r2^{K_r})$.

\subsection{Adaptive Discrete Pilot-Length Selection}
\label{subsec:adaptive_pilot_selection}

We select the pilot length every $T_{\rm A}\geq1$ slots to adapt to channel statistics, pilot activity, and processing resources. Epoch $s$ starts at $t_s$ and uses a fixed configuration. Let $\mathcal I_s$ contain the available channel moments, fading and mobility statistics, activity estimates, ADC parameters, processing budget, and previous pilot configuration. For tracker $a\in\{\mathrm C,\mathrm D\}$, each candidate uses its prescribed partition and initial tracking moments. Define the slot-level prelog-free rate as $R_{{\rm PHY},t}^{a}(\tau_p) \triangleq\sum_{k\in\mathcal D_t} \log_2(1+\mathrm{SINR}_{t}^{a,(k)}(\tau_p))$. Its predicted epoch average is
\begin{equation}
\overline{\Rphy}_{s}^{a}(\tau_p) \triangleq\frac{1}{T_{\rm A}} \sum_{h=0}^{T_{\rm A}-1} \mathbb E\!\left[ R_{{\rm PHY},t_s+h}^{a}(\tau_p) \mid\mathcal I_s\right].
\label{eq:adaptive_phy_rate}
\end{equation}
The predicted net rate is $\overline{\Rnet}_{s}^{a}(\tau_p) =(1-\tau_p/\tau_{\rm sl})
\overline{\Rphy}_{s}^{a}(\tau_p)$. The conditional expectation accounts for future channel evolution, pilot and data activity, quantized observations, and tracker updates. All candidates follow the same pilot-power policy. For Q-DPDAF, the posterior activity marginal of user $k_j\in\mathcal G_r$ is $\widehat a_{k_j,t} =\sum_{\mathbf q\in\mathcal Q_r} \omega_{r,t}(\mathbf q)q_j$. When access probabilities are unknown, we update $\widehat\lambda_{k,s} =(1-\nu)\widehat\lambda_{k,s-1} +\nu\overline a_{k,s-1}$, where $0<\nu\leq1$, $\overline a_{k,s-1}$ averages the posterior marginals over the previous epoch, and
$\widehat\lambda_{k,0}\in[0,1]$ is initialized from prior information. This plug-in estimate need not be unbiased. Q-JCKF instead uses observed pilot-activity indicators. The per-slot budget defines $\mathcal P_{{\rm C},s}^{a} \triangleq\{\tau_p\in\mathcal P_{\rm feas}: \mathcal C_a(\tau_p)\leq\mathcal C_{\max,s}\}$. For Q-DPDAF,
$\mathcal C_{\rm D}(\tau_p) =\mathcal C_{\rm D}^{\rm bal}(\tau_p)$ from \eqref{eq:dpdaf_complexity_near_balanced}. For Q-JCKF, $\mathcal C_{\rm C}(\tau_p)
=c_{\rm C}L[ (\tau_p-s_\tau)m_\tau^2 +s_\tau(m_\tau+1)^2+NK]$. Both costs are nonincreasing in $\tau_p$. We assume $\mathcal P_{{\rm C},s}^{a}\neq\varnothing$; candidate-evaluation costs are treated in Section~IV-D.

Let $\Gamma_s^a(\tau_p,\tau_{p,s-1})\geq0$ denote the reconfiguration penalty in net spectral-efficiency units, with $\Gamma_s^a(\tau,\tau)=0$. The existing partition is retained if the pilot length is unchanged. The one-epoch design is
\begin{equation}
\tau_{p,s}^{a,\star} \in\arg\max_{\tau_p\in\mathcal P_{{\rm C},s}^{a}} \big\{
\overline{\Rnet}_{s}^{a}(\tau_p) -\Gamma_s^a(\tau_p,\tau_{p,s-1}) \big\}.
\label{eq:adaptive_discrete_design}
\end{equation}

We model the reconfiguration overhead as $n_{\rm cfg}\geq0$ equivalent payload symbols per epoch, valued at the predicted epoch-average prelog-free rate:
\begin{equation}
\Gamma_s^a(\tau_p,\tau_{p,s-1}) =\frac{n_{\rm cfg}}{T_{\rm A}\tau_{\rm sl}} \overline{\Rphy}_{s}^{a}(\tau_p) \mathbbm{1}_{\{\tau_p\neq\tau_{p,s-1}\}}. \label{eq:reconfiguration_symbol_cost}
\end{equation}
The effective payload fraction is then $\eta_{u,s}^{\rm eff}(\tau_p) =1-\tau_p/\tau_{\rm sl} -n_{\rm cfg} \mathbbm{1}_{\{\tau_p\neq\tau_{p,s-1}\}}/ (T_{\rm A}\tau_{\rm sl})$.
A switching candidate must satisfy $n_{\rm cfg}\leq T_{\rm A}(\tau_{\rm sl}-\tau_p)$; the unchanged configuration remains admissible if it meets the processing budget. For this overhead model, the selector is restricted to these admissible configurations, and their set is assumed nonempty. With zero reconfiguration cost and common epoch-start information, adaptation cannot underperform any fixed candidate that is feasible for every realization of $\mathcal I_s$ in this one-epoch comparison; this does not imply long-horizon dominance because current decisions affect future tracking states. For a constant switching penalty, let
\begin{inlineequation}
\Gamma_s^a(\tau_p,\tau_{p,s-1}) =\gamma_s \mathbbm{1}_{\{\tau_p\neq\tau_{p,s-1}\}}, \qquad \gamma_s>0. \label{eq:constant_switching_cost}
\end{inlineequation}
The best candidate without switching cost is $\tau_{b,s}^{a} \in\arg\max_{\tau_p\in\mathcal P_{{\rm C},s}^{a}} \overline{\Rnet}_{s}^{a}(\tau_p)$. 

\begin{proposition}\label{prop:adaptive_hysteresis}
If the previous pilot length is feasible, switching is optimal under \eqref{eq:constant_switching_cost} if and only if 
\begin{inlineequation}
\overline{\Rnet}_{s}^{a}(\tau_{b,s}^{a}) -\overline{\Rnet}_{s}^{a}(\tau_{p,s-1}) >\gamma_s. \label{eq:hysteresis_condition}
\end{inlineequation}
Ties are resolved against switching.
\end{proposition}
\begin{IEEEproof}
If the unconstrained maximizer differs from the previous pilot length, its switching-adjusted utility is $\overline{\Rnet}_{s}^{a}(\tau_{b,s}^{a})-\gamma_s$, whereas retaining $\tau_{p,s-1}$ yields $\overline{\Rnet}_{s}^{a}(\tau_{p,s-1})$. Hence, switching is preferred exactly when \eqref{eq:hysteresis_condition} holds. If the previous length is also a maximizer, the difference is zero, and the prescribed tie rule retains it.
\end{IEEEproof}

If the previous length is infeasible, the constant penalty is common to all feasible switching candidates and thus does not change their ordering. Under symbol-equivalent overhead, both the adjusted utility and its admissibility condition apply. Regrouping requires transferring stored tracking moments. At epoch $s$, let $\mathbf m_{l,s}^{\rm g}$ stack the user estimates at AP $l$ and construct $\mathbf P_{l,s}^{\rm g}$ from available within-group covariance blocks, using moment-matched blocks for Q-DPDAF and zeroing unavailable cross-group blocks. For the new partition $\mathcal G_s=\{\mathcal G_{r,s}\}$, let $\mathbf S_{r,s}$ select the $NK_{r,s}$ components of group $\mathcal G_{r,s}$. The transferred moments are $\mathbf m_{lr,s}^{\rm init} =\mathbf S_{r,s}\mathbf m_{l,s}^{\rm g}$ and $\mathbf P_{lr,s}^{\rm init} =\mathbf S_{r,s}\mathbf P_{l,s}^{\rm g} \mathbf S_{r,s}^{\mathrm H}$. With $\mathbf D_{r,s} \triangleq\mathbf S_{r,s}^{\mathrm H}\mathbf S_{r,s}$, the partition gives $\sum_r\mathbf D_{r,s}=\mathbf I$ and $\mathbf D_{r,s}\mathbf D_{j,s}=\mathbf0$ for $r\neq j$. The retained covariance is $\Pi_{\mathcal G_s}(\mathbf P_{l,s}^{\rm g}) \triangleq\sum_r\mathbf D_{r,s} \mathbf P_{l,s}^{\rm g}\mathbf D_{r,s}$. This Frobenius-orthogonal projection preserves positive semidefiniteness, the trace, and the within-group blocks retained in $\mathbf P_{l,s}^{\rm g}$, while removing cross-group correlations. Unavailable cross-group correlations remain zero, so the transferred covariance need not equal the full posterior covariance.

For a new Q-DPDAF group $\mathcal G_{r,s} =\{k_1,\ldots,k_{K_{r,s}}\}$, independent pilot activity gives the prior $\pi_{r,s}(\mathbf q) =\prod_{j=1}^{K_{r,s}} \widehat\lambda_{k_j,s}^{q_j} (1-\widehat\lambda_{k_j,s})^{1-q_j}$, where $\mathbf q\in\mathcal Q_{r,s} \triangleq\{0,\allowbreak{}1\}^{K_{r,s}}$. The previous groupwise posterior weights are not directly transferred to the new hypothesis space. The selector in \eqref{eq:adaptive_discrete_design} optimizes the current $T_{\rm A}$-slot epoch, not subsequent decisions. For fixed operating statistics and budget, $T_{\rm A}=1$, $\Gamma_s^a\equiv0$, and predicted rates matching the static model, it reduces to \eqref{eq:netrate_discrete_optimum} when the complexity constraint is inactive. With an active constraint, Q-DPDAF reduces to \eqref{eq:complexity_aware_discrete_optimum}; Q-JCKF follows the analogous constrained design. The exhaustive selector is the reference for Section~IV-D.

\subsection{Analytical Low-Complexity Pilot-Length Selection}
\label{subsec:low_complexity_selection}

The exhaustive selector in Section~\ref{subsec:adaptive_pilot_selection} evaluates all feasible pilot lengths. We derive an exact adjacent-rate test and a sufficient condition for logarithmic search, treating switching costs separately. At epoch $s$, order the feasible set as $\mathcal P_{{\rm C},s}^{a} =\{\tau_1,\ldots,\tau_M\}$, with $\tau_1<\cdots<\tau_M$. For $M=1$, select the sole candidate. For $M\geq2$, let
$R_i\triangleq\overline{\Rphy}_{s}^{a}(\tau_i)>0$ and $U_i\triangleq\overline{\Rnet}_{s}^{a}(\tau_i) =(\tau_{\rm sl}-\tau_i)R_i/\tau_{\rm sl}$. 
For adjacent candidates, $U_{i+1}\geq U_i$ if and only if $R_{i+1}/R_i\geq
(\tau_{\rm sl}-\tau_i)/ (\tau_{\rm sl}-\tau_{i+1})$. Equivalently, with $\Delta\tau_i\triangleq\tau_{i+1}-\tau_i$, $(R_{i+1}-R_i)/R_i \geq\Delta\tau_i/ (\tau_{\rm sl}-\tau_{i+1})$. This exact comparison balances physical-layer rate gain against payload loss without assuming smooth pilot-length dependence. Define the normalized adjacent log-rate score $S_i\triangleq\Delta\tau_i^{-1}\ln(U_{i+1}/U_i)$; its sign gives the exact adjacent net-rate ordering. For a positive, differentiable rate extension,
\begin{equation}
\lim_{\substack{\tau_i\to\tau\\  \Delta\tau_i\to0}}S_i =\frac{d}{d\tau} \ln\overline{\Rphy}_{s}^{a}(\tau) -\frac{1}{\tau_{\rm sl}-\tau}. \label{eq:discrete_to_continuous_limit}
\end{equation}
This recovers \eqref{eq:pilot_opt_condition} for the continuous extension, not the integer pilot grid. 

The adjacent test alone does not ensure global optimality: regrouping, activity uncertainty, and interference may yield nonunimodal rates. Define
\begin{inlineequation}
F_s^a(\tau)\triangleq \ln\!\Big[ \big(1-\frac{\tau}{\tau_{\rm sl}}\big) \overline{\Rphy}_{s}^{a}(\tau) \Big]. \label{eq:log_net_rate_surrogate}
\end{inlineequation}

\begin{proposition}\label{prop:one_crossing_condition}
Suppose a positive, twice-differentiable extension $\overline{\Rphy}_{s}^{a}(\tau)$ matches all candidate rates and satisfies 
\begin{equation}
\frac{d^2}{d\tau^2} \ln\overline{\Rphy}_{s}^{a}(\tau) <\frac{1}{(\tau_{\rm sl}-\tau)^2}  \label{eq:one_crossing_sufficient_condition}
\end{equation}
for $\tau\in[\tau_1,\tau_M]$. Then $F_s^a$ is strictly concave and $S_1>S_2>\cdots>S_{M-1}$. Thus, the sampled net-rate sequence is unimodal, with at most one adjacent tie at the maximizer.
\end{proposition}
\begin{IEEEproof}
\leavevmode\looseness=0 Differentiating \eqref{eq:log_net_rate_surrogate} gives\allowbreak{} $F_s^{a\,\prime\prime}(\tau)
=\allowbreak (d^2/d\tau^2)\allowbreak{}\ln\overline{\Rphy}_{s}^{a}(\tau) -(\tau_{\rm sl}-\tau)^{-2}<0$. Each $S_i$ is a secant slope of this strictly concave function, so consecutive scores strictly decrease.
\end{IEEEproof}

Log-concavity of $\overline{\Rphy}_{s}^{a}(\tau)$ is a simpler sufficient condition, but neither condition is guaranteed for Q-JCKF or Q-DPDAF. Under Proposition~\ref{prop:one_crossing_condition}, choose $\tau_M$ if all $S_i>0$. Otherwise, let $j=\min\{i:S_i\leq0\}$. Select $\tau_j$ if $S_j<0$, or $\tau_{j+1}$ if $S_j=0$. This handles boundary optima and favors the longer pilot in a tie. Zero-rate candidates are compared directly; without certification, exhaustive rate comparisons remain the exact alternative. If the one-crossing condition can be certified without a full rate sweep, binary search finds the first nonpositive score using $N_{\rm pair}^{\rm BS}=\mathcal O(\log M)$ pairwise tests. Let $\mathcal C_{\rm pred}^{a}$ bound rate-prediction cost per candidate and $\mathcal C_{\rm cert}^{a}$ the certification cost. Then $\mathcal C_{\rm sel}^{\rm EX}
=\mathcal O(M\mathcal C_{\rm pred}^{a})$ and $\mathcal C_{\rm sel}^{\rm BS}
=\mathcal O(\mathcal C_{\rm cert}^{a} +\mathcal C_{\rm pred}^{a}\log M)$. A computational advantage requires inexpensive certification; otherwise, no sublinear guarantee is claimed. These selection costs are separate from the filtering workload in
Section~\ref{subsec:complexity_aware_design}. If the previous length remains feasible, write $\tau_{p,s-1}=\tau_{j_0}$. Starting at $j_0$, move right while $S_j\geq0$ or left while $S_{j-1}<0$, within the candidate bounds. Under the certified condition, the selected index $j^\star$ is reached in $N_{\rm step}^{\rm WS} =\mathcal O(d_s+1)$ steps, where $d_s\triangleq|j^\star-j_0|$. Warm-start search can reduce work when $d_s\ll M$; otherwise, certified binary search remains available.

Complexity feasibility is checked first. Let $\tau_{p,C,s}^{a} \triangleq\min\mathcal P_{{\rm C},s}^{a}$. All shorter lengths are infeasible because the filtering costs are nonincreasing. For the constant penalty in \eqref{eq:constant_switching_cost}, apply \eqref{eq:hysteresis_condition} when the previous length remains feasible. For the symbol-equivalent penalty in \eqref{eq:reconfiguration_symbol_cost}, define
$\tau_{\rm sl}^{\rm sw} \triangleq\tau_{\rm sl} -n_{\rm cfg}/T_{\rm A}$. For two switching candidates with $R_i,R_{i+1}>0$ and $\tau_i<\tau_{i+1}<\tau_{\rm sl}^{\rm sw}$, the longer pilot is no worse if and only if $R_{i+1}/R_i\geq
(\tau_{\rm sl}^{\rm sw}-\tau_i)/ (\tau_{\rm sl}^{\rm sw}-\tau_{i+1})$. The best switching candidate maximizes $(\tau_{\rm sl}^{\rm sw}-\tau_i) R_i/\tau_{\rm sl}$
over admissible switching lengths, excluding the unchanged configuration. A switching candidate at $\tau_i=\tau_{\rm sl}^{\rm sw}$ has zero adjusted rate and is compared directly. If the previous length remains feasible, compare its unpenalized utility with the best switching utility; $\tau_{\rm sl}^{\rm sw}$ must not be used for the unchanged configuration.

For $\tau<\tau_{\rm sl}^{\rm sw}$, \eqref{eq:one_crossing_sufficient_condition} also ensures strict concavity of the switching-adjusted log-rate, since $(\tau_{\rm sl}^{\rm sw}-\tau)^{-2} \geq(\tau_{\rm sl}-\tau)^{-2}$. Thus, certified search applies to
positive-rate switching candidates. Without low-cost certification, exhaustive optimization of
\eqref{eq:adaptive_discrete_design} remains the exact benchmark. No universal one-crossing property is assumed for either tracker.

\section{Operating-Regime Characterization}
\label{sec:operating_regimes}

We examine how operating conditions affect the preferred pilot length and its rate-driven selection boundaries. Let $\boldsymbol{\theta} =(\mathbf b,\allowbreak{}\boldsymbol{\varrho},\allowbreak{} \boldsymbol{\lambda},\allowbreak{} K,\allowbreak{}\rho_p,\allowbreak{}\mathcal C_{\max})$ collect ADC resolutions, temporal correlations, pilot-access probabilities, user load, per-symbol pilot power, and processing budget. Here, $\boldsymbol{\varrho}$ collects the one-slot channel-correlation coefficients of Section~II. We use the fixed per-symbol pilot-power policy and hold other operating parameters, including slot length, geometry, and large-scale fading, fixed unless stated otherwise. For tracker $a\in\{\mathrm C,\mathrm D\}$, define $ U^a(\tau_p;\boldsymbol{\theta}) \triangleq \big(1-\frac{\tau_p}{\tau_{\rm sl}}\big)
R_{\rm PHY}^a(\tau_p;\boldsymbol{\theta})$, where $R_{\rm PHY}^a$ is the average prelog-free UatF rate in Section~IV-A. 

The complexity-aware operating-point design is $\tau_p^{a,\star}(\boldsymbol{\theta}) \in\arg\max_{\tau_p\in \mathcal P_{\rm C}^a(\boldsymbol{\theta})} U^a(\tau_p;\boldsymbol{\theta})$, where $\mathcal P_{\rm C}^a(\boldsymbol{\theta}) \triangleq\{\tau_p\in\mathcal P_{\rm feas}: \mathcal C_a(\tau_p;K)\leq\mathcal C_{\max}\}$ is nonempty. At fixed $L$, $N$, and workload coefficients, the feasible set depends directly on $K$, $\mathcal C_{\max}$, and $\tau_{\rm sl}$ through $\mathcal P_{\rm feas}$. Under the workload proxies of Section~IV-B, with $c_{\rm C}$ and $c_{\rm D}$ fixed, ADC resolution, mobility, activity probabilities, and pilot power do not directly affect the modeled filtering cost at fixed $K$, $L$, and $N$. Ties favor the longest pilot, and reconfiguration costs are excluded. For feasible $\tau_i<\tau_j$ with positive physical-layer rates, define  $\Psi_{ij}^a(\boldsymbol{\theta}) \triangleq \ln\frac{R_{\rm PHY}^a(\tau_j; \boldsymbol{\theta})} {R_{\rm PHY}^a(\tau_i;\boldsymbol{\theta})} -\ln\frac{\tau_{\rm sl}-\tau_i} {\tau_{\rm sl}-\tau_j}$. Since $\Psi_{ij}^a =\ln[U^a(\tau_j;\boldsymbol{\theta})/ U^a(\tau_i;\boldsymbol{\theta})]$, its sign gives the exact pairwise net-rate ordering. The locus $\Psi_{ij}^a=0$ is a rate-driven selection boundary only if both lengths are feasible, jointly maximize the net rate, and exchange preference locally.

A change in feasibility may also alter the optimum, but a budget boundary need not cause a switch. For a continuous parameter $x$, assume both lengths remain feasible and their rates are positive and differentiable. At fixed slot length, $\frac{\partial\Psi_{ij}^a}{\partial x} =\frac{\partial}{\partial x} \ln R_{\rm PHY}^a(\tau_j; \boldsymbol{\theta})-\frac{\partial}{\partial x} \ln R_{\rm PHY}^a(\tau_i;\boldsymbol{\theta})$. This derivative measures relative rate sensitivity, not monotonicity of the optimal length. At a regular boundary $x^\star(y)$, $dx^\star/dy =-(\partial\Psi_{ij}^a/\partial y)/ (\partial\Psi_{ij}^a/\partial x)$, provided the denominator is nonzero and both lengths remain feasible. Discrete ADC resolutions and user loads require finite comparisons. With rates fixed, changing only $\mathcal C_{\max}$ affects feasibility, not pairwise scores.

\subsection{ADC Resolution and Pilot Power}

For the fixed-loading benchmark of Section~III-B, the per-symbol measurement-information factor at AP $l$ is $\zeta_l=\frac{\alpha_l\rho_p}{D_l}$, where $D_l\triangleq1+(1-\alpha_l)\rho_p B_l^p$. Treating $\alpha_l$ and $\rho_p$ as continuous sensitivity parameters while holding $B_l^p$ fixed, $\frac{\partial\zeta_l}{\partial\alpha_l} =\frac{\rho_p(1+\rho_pB_l^p)} {D_l^2}>0$, $\frac{\partial\zeta_l}{\partial\rho_p} =\frac{\alpha_l}{D_l^2}>0$, and $\frac{\partial^2\zeta_l}{\partial\rho_p^2} =-\frac{2\alpha_l(1-\alpha_l)B_l^p} {D_l^3}\leq0$.  Thus, information increases with ADC gain and pilot power, with diminishing power gains when $\alpha_l<1$ and $B_l^p>0$.  Define the dimensionless quantization loading $\chi_{Q,l}\triangleq (1-\alpha_l) \rho_pB_l^p$. For $\chi_{Q,l}\ll1$, $\zeta_l\simeq\alpha_l\rho_p$; for $\chi_{Q,l}\gg1$, $\zeta_l\simeq \alpha_l/[(1-\alpha_l)B_l^p]$. The latter is the high-power limit for $\alpha_l<1$ and $B_l^p>0$, whereas ideal ADCs give $\zeta_l=\rho_p$. The approximate crossover is $\chi_{Q,l}\simeq1$. Using the high-resolution AQNM approximation $1-\alpha_l\simeq c_q2^{-2b_l}$, where $c_q>0$ is the calibration coefficient, gives $b_{Q,l}\simeq \tfrac12\log_2(c_q\rho_pB_l^p)$. This continuous indicator is valid only within the approximation range; it is neither an exact bit requirement nor a pilot-length switching threshold. For the all-active balanced benchmark of Section~III-B, with fixed $p_l^->0$, the marginal covariance reduction is $G_l\triangleq-\partial p_l^+/\partial\tau_p =\zeta_l(p_l^-)^2/(1+\zeta_lKp_l^-)$. For fixed $K$ and $p_l^-$, $\partial G_l/\partial\zeta_l =(p_l^-)^2/(1+\zeta_lKp_l^-)^2>0$. Greater information thus increases the marginal covariance gain in this benchmark, without ordering the net-rate-optimal lengths.

\subsection{Mobility and Prediction Uncertainty}

Consider the scalar model of Section~III-C with constant large-scale variance $\beta$ and temporal correlation $\varrho$, corresponding to Section~II. Let $\mu\triangleq1-|\varrho|^2$. The predicted variance is
\begin{inlineequation}
p_t^{-}=|\varrho|^2p_{t-1}^{+} +\beta(1-|\varrho|^2)=p_{t-1}^{+}+\mu(\beta-p_{t-1}^{+}). \label{eq:mobility_prediction_variance}
\end{inlineequation}
For $p_{t-1}^+\leq\beta$, as preserved under stationary initialization and the scalar update, $\partial p_t^-/\partial\mu=\beta-p_{t-1}^+\geq0$. Thus, temporal decorrelation increases prediction uncertainty under this condition. Time-varying large-scale fading requires the full state model of Section~II.

For fixed information $\xi>0$, the observation-induced variance reduction is $\Delta p_t\triangleq p_t^{-}-p_t^{+} =\xi(p_t^{-})^2/(1+\xi p_t^{-})$, with $\partial\Delta p_t/\partial p_t^{-}=\xi p_t^{-}(2+\xi p_t^{-})/ (1+\xi p_t^{-})^2>0$ for $p_t^{-}>0$.
Hence, greater prediction uncertainty produces a larger absolute update reduction under fixed information, but also a larger posterior variance; it does not imply improved tracking.
For $0<p_{t-1}^+\leq\beta$, define $\chi_M\triangleq \mu(\beta-p_{t-1}^+) /p_{t-1}^+$. The prediction increment is small relative to the preceding posterior variance when $\chi_M\ll1$, and comparable or larger when $\chi_M\gtrsim1$. These regimes do not imply a monotone net-rate response to mobility.

\subsection{Pilot Activity and Active Co-Pilot Load}

Assume a common pilot-access probability $0<\lambda<1$. For $\tau_p\in\mathcal P_{\rm bal}$, let $K_r=K/\tau_p$. Select a tagged user uniformly from all $K$ users and condition on its pilot being active. Its active co-pilot count follows $N_{\rm co}\sim \mathrm{Binomial}(K_r-1,\lambda)$, with mean $\chi_A(\tau_p) \triangleq\lambda(K/\tau_p-1)$. The collision probability is 
\begin{inlineequation}
P_{\rm col}(\tau_p,\lambda) =1-(1-\lambda)^{K/\tau_p-1}. \label{eq:active_collision_probability}
\end{inlineequation}

For an integer near-balanced partition, let $m_\tau=\lfloor K/\tau_p\rfloor$ and $s_\tau=K-\tau_pm_\tau$. Weighting each group by its share of users in the same tagged-user experiment gives 
\begin{equation}
\begin{aligned}
P_{\rm col}^{\rm nb}(\tau_p,\lambda) =1 &-\frac{(\tau_p-s_\tau)m_\tau}{K} (1-\lambda)^{m_\tau-1}\\
&-\frac{s_\tau(m_\tau+1)}{K} (1-\lambda)^{m_\tau}. \end{aligned}
\label{eq:near_balanced_collision_probability}
\end{equation}
For $s_\tau=0$, this reduces to \eqref{eq:active_collision_probability}. For $K_r\geq2$,
$\partial P_{\rm col}/\partial\lambda =(K_r-1)(1-\lambda)^{K_r-2}>0$. In the continuous balanced-group extension, $0<\tau_p<K$ gives $\partial P_{\rm col}/\partial\tau_p =\frac{K}{\tau_p^2} (1-\lambda)^{K/\tau_p-1} \ln(1-\lambda)<0$. Thus, collisions increase with activity and decrease with pilot length in this model; the derivative does not represent discrete near-balanced regrouping.

For near-balanced groups, the mean active co-pilot count is $\chi_A^{\rm nb}(\tau_p)
=\frac{\lambda}{K} \sum_{r=1}^{\tau_p}K_r(K_r-1)$, which reduces to $\chi_A(\tau_p)$
for equal-sized groups. For independent Bernoulli activity, $H_r=K_rh_2(\lambda)$ and
$\sum_rH_r=Kh_2(\lambda)$, which is independent of $\tau_p$. Thus, regrouping changes groupwise uncertainty and hypothesis dimensions, but not the total prior activity entropy;
neither entropy nor active co-pilot load alone determines the net-rate optimum.

\subsection{User Load and Computational Feasibility}

For the continuous equal-group model of Section~IV-B, $\overline{\mathcal C}_{\rm D}(\tau_p;K) =c_{\rm D}LN^3K^2 2^{K/\tau_p}/\tau_p$. At fixed $\tau_p$, $L$, $N$, and $c_{\rm D}$, $\partial\ln\overline{\mathcal C}_{\rm D}/ \partial K =2/K+(\ln2)/\tau_p>0$.
For fixed $\mathcal C_{\max}$, implicit differentiation of the relaxed complexity threshold gives $\frac{d\bar\tau_{p,C}}{dK} =\frac{ 2\bar\tau_{p,C}^{\,2}/K+ \bar\tau_{p,C}\ln2}
{\bar\tau_{p,C}+K\ln2}>0$. Thus, greater user load raises the continuous complexity threshold. The exact integer threshold follows \eqref{eq:discrete_complexity_threshold} and may change discontinuously with $K$. No feasible length exists when $\mathcal C_{\rm D}^{\rm bal} (\max\mathcal P_{\rm feas}) >\mathcal C_{\max}$. At fixed $\tau_p$, the continuous balanced-group extension also gives $\partial\chi_A/\partial K =\lambda/\tau_p>0$. These derivatives concern continuous extensions; integer changes in $K$ alter group sizes and collision statistics discretely. Net-rate comparisons across user loads also require the corresponding user geometry and large-scale fading.

\subsection{Coupled Operating Regimes}

Operating conditions interact through aggregate received pilot loading. For fixed large-scale fading, $\mathbb E_{\mathbf q_t}[B_{l,t}^{p}] =\sum_{k=1}^{K} \lambda_k\beta_{l,t}^{(k)}$. With common $\lambda$ and homogeneous $\beta_{l,t}^{(k)}=\beta_l$, this becomes $\lambda K\beta_l$, giving the mean quantization loading $\overline\chi_{Q,l} \triangleq(1-\alpha_l)\rho_p\lambda K\beta_l$. Thus, ADC resolution, pilot power, activity, and user load jointly affect distortion. Because measurement information depends nonlinearly on loading, substituting the mean loading does not generally give the mean information coefficient. The indicators $\chi_{Q,l}$, $\chi_A$, and $\chi_M$ describe quantization loading, active co-pilot load, and mobility-induced prediction uncertainty. For Q-DPDAF, define processing utilization $\chi_C(\tau_p) \triangleq\mathcal C_{\rm D}^{\rm bal}(\tau_p)/ \mathcal C_{\max}$. Unlike the estimation-side indicators, $\chi_C>1$ directly indicates a violation of the modeled processing budget. Let $\tau_1<\cdots<\tau_M$ denote the complexity-feasible lengths with positive rates, and set $\Psi_i^a\triangleq \Psi_{i,i+1}^a(\boldsymbol{\theta})$. For $M=1$, select the sole candidate. If all $\Psi_i^a<0$, the optimum is $\tau_1$; if all $\Psi_i^a>0$, it is $\tau_M$. When physical-layer rates are nondecreasing, the former case means payload loss outweighs the rate gain. Under the one-crossing condition of Section~\ref{subsec:low_complexity_selection}, a strict interior optimum $\tau_j$ satisfies
$\Psi_{j-1}^a>0$ and $\Psi_j^a<0$, for $2\leq j\leq M-1$. Ties favor the longer pilot. Without one-crossing, adjacent tests alone do not establish global optimality. For Q-DPDAF, let $\tau_{p,\rm net}^{\rm D,\star}$ be the largest unconstrained net-rate maximizer over $\mathcal P_{\rm feas}$. Suppose $\mathcal C_{\rm D}^{\rm bal} (\tau_{p,\rm net}^{\rm D,\star}) >\mathcal C_{\max}$, while the feasible set is nonempty. If the sufficient strict one-crossing condition of Proposition~\ref{prop:one_crossing_condition} holds over the entire admissible pilot-length set, then $\tau_{p,\rm CA}^{\rm D,\star} =\tau_{p,C}$. Indeed, all unconstrained maximizers are infeasible, and the feasible lengths lie on the strictly decreasing side of the net-rate sequence. Certification only on the feasible set does not establish this result. Indicators capture physical and computational effects, but none alone can determine the optimal pilot length. Preferred configurations may change when globally maximizing candidates exchange preference or when feasibility changes. Together with the feasibility constraints, $\Psi_{ij}^a(\boldsymbol{\theta})=0$ characterizes rate-driven preference boundaries for continuous operating parameters, while discrete ADC resolutions and user loads require finite comparisons. The study examines the corresponding ADC-resolution--pilot-power, mobility--access-probability, and user-load--processing-budget regimes.

\section{Numerical Results}

Unless stated otherwise, the simulations use $K=30$ users, $L=25$ APs with $N=4$ antennas per AP, slot length $\tau_{\rm sl}=100$, $2$-bit ADCs, and nominal pilot-access probability $\lambda_k=0.5$. The reference configuration is $\tau_p=5$, yielding $K_r=6$ and $\tau_u=95$. Mobility follows the temporal-correlation model of Section~II, and independent link shadowing is included unless stated otherwise. The uplink uses common data power and MRC with CPU-level combining. Reported spectral efficiencies are UatF rates under the Gaussian-AQNM surrogate unless noted otherwise. A fixed user ordering is used across candidate pilot lengths to construct the prescribed near-balanced groups. All methods within a comparison use the same pilot-power policy, grouping rule, replica realizations, and matched tracker initialization. The default pilot-length experiments use fixed per-symbol pilot power, $E_p=\tau_p\rho_p$; fixed-total-energy operation is examined separately. For each layout, MC replicas share the prescribed slow-time large-scale-fading trajectory, while pilot activity, small-scale fading, and receiver noise are generated independently across replicas. A common warm-up interval is discarded before averaging. Physical pilot powers in dBm are mapped to the unit-noise model through $\rho_p=P_p/\sigma_n^2$, using a $180$-kHz bandwidth, a $9$-dB receiver noise figure, and $T=290$~K.

\begin{table*}[!t]
\centering
\begin{minipage}[t]{.632\textwidth}
\centering\footnotesize
\centering
\caption{Baseline Simulation Parameters}
\label{tab:simparams}
\setlength{\tabcolsep}{2pt}
\begin{tabular}{@{}llll@{}}
\toprule
Parameter & Baseline value & Parameter & Baseline value \\
\midrule
Users $K$ & 30 &
APs $L$ & 25 \\
Antennas/AP $N$ & 4 &
Slot length $\tau_{\rm sl}$ & 100 \\
Reference pilot length $\tau_p$ & 5 &
Nominal pilot activity $\lambda_k$ & 0.5 \\
ADC resolution & 2 bits &
Shadowing std. & 8 dB when enabled \\
Path-loss exponent & 3.5 in geometry studies &
Pilot/data powers & Experiment-specific \\
\bottomrule
\end{tabular}
\end{minipage}\hfill%
\begin{minipage}[t]{.355\textwidth}
\centering\footnotesize
\centering
\caption{High-Activity Q-DPDAF Conditional UatF Rate Validation}
\label{tab:mixture_rate_validation}
\setlength{\tabcolsep}{1.8pt}
\begin{tabular}{@{}lccc@{}}
\toprule
Operating point & \shortstack{$b=1$,\\$\lambda_k=0.90$} & \shortstack{$b=2$,\\$\lambda_k=0.85$} & \shortstack{$b=3$,\\$\lambda_k=0.82$} \\
\midrule
Direct MC      & 0.6462 & 1.7359 & 2.5039 \\
Mixture-aware  & 0.6463 & 1.7360 & 2.5048 \\
Moment-matched & 0.6463 & 1.7373 & 2.5055 \\
$e_{\rm mix}$ (\%) & 0.012 & 0.005 & 0.035 \\
$e_{\rm MM}$ (\%)  & 0.002 & 0.074 & 0.029 \\
\bottomrule
\end{tabular}
\end{minipage}
\end{table*}

\subsection{Tracking and Rate-Model Validation}

\begin{figure*}[!t]
\centering
\subfloat{
    \includegraphics[trim=0bp 0bp 0bp 11.8bp,clip,width=0.23\textwidth]{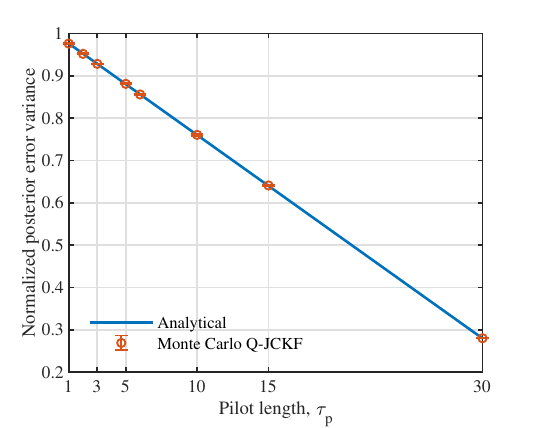}
    \label{fig:fig1a}
}
\hfill
\subfloat{
    \includegraphics[trim=0bp 0bp 0bp 11.8bp,clip,width=0.23\textwidth]{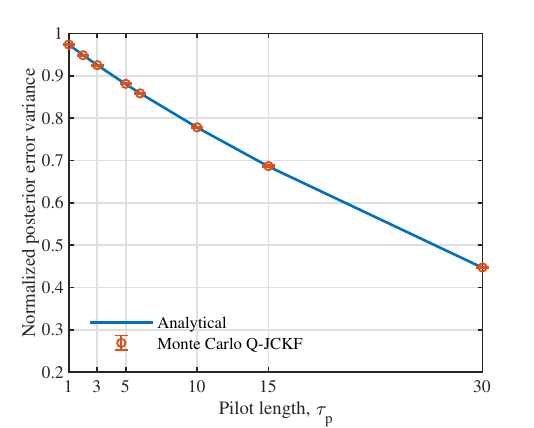}
    \label{fig:fig1b}
}
\hfill
\subfloat{
    \includegraphics[trim=0bp 0bp 0bp 14.1bp,clip,width=0.23\textwidth]{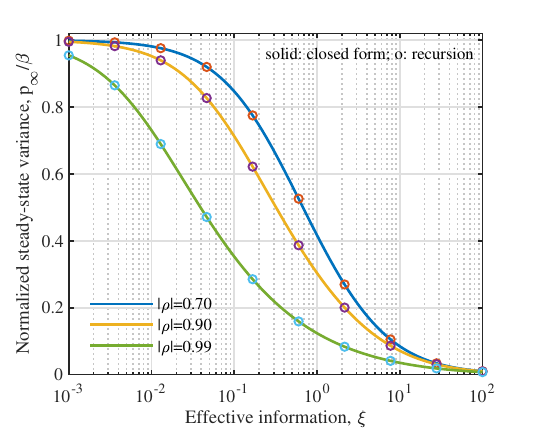}
    \label{fig:fig1c}
}
\hfill
\subfloat{
    \includegraphics[trim=0bp 0bp 0bp 13.8bp,clip,width=0.23\textwidth]{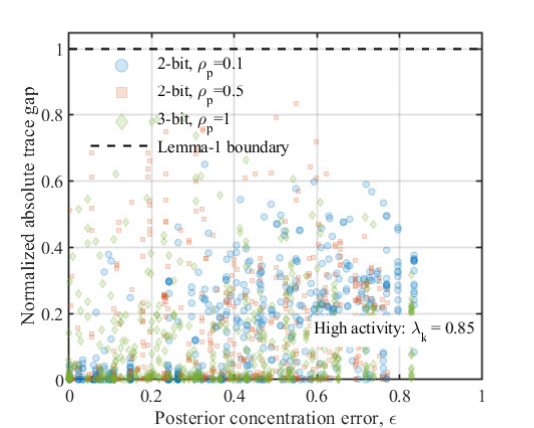}
    \label{fig:fig1d}
}
\caption{Validation of the conditional tracking-covariance results and the Q-DPDAF posterior-concentration trace-gap bound in Section~III. From left to right: (a) Fixed per-symbol pilot power. (b) Fixed total pilot energy. (c) Scalar steady-state validation. (d) High-activity Q-DPDAF trace-gap bound.}
\label{fig:fig1}
\end{figure*}

Figs.~\ref{fig:fig1a} and~\ref{fig:fig1b} validate the all-active, exactly balanced Q-JCKF covariance benchmark of Section~III-B under matched isotropic predicted covariances. The reported metric is the average posterior error variance normalized by the average predicted variance. With fixed per-symbol pilot power, the analytical value decreases from $0.975986$ at $\tau_p=1$ to $0.279572$ at $\tau_p=30$, versus MC values of $0.975837$ and $0.279952$, with a maximum absolute relative discrepancy of $0.1575\%$. Under fixed total pilot energy, $E_p=5\rho_{p,\mathrm{ref}}$, the analytical variance decreases from $0.973549$ to $0.446414$, versus $0.973400$ and $0.447080$ from MC, with a maximum discrepancy of $0.1493\%$. The results reproduce the affine decrease under fixed per-symbol power and the decreasing, convex trend under fixed energy, without implying the same ordering of net spectral efficiency. Fig.~\ref{fig:fig1c} validates the scalar steady-state result of Section~III-C. The closed-form $p_\infty/\beta$ and converged Riccati recursion agree over $10^{-3}\leq\xi\leq10^2$ for $|\rho|\in\{0.70,0.90,0.99\}$, with a maximum relative discrepancy of $4.702\times10^{-12}$. The curves recover $p_\infty/\beta\to1$ as $\xi\to0$ and $p_\infty/\beta\to0$ with increasing measurement information; for fixed $\xi>0$, stronger temporal correlation reduces the steady-state error through the smaller process-innovation variance.

Fig.~\ref{fig:fig1d} evaluates the Q-DPDAF trace-gap bound in Lemma~\ref{lem:dpdaf_tau_bound} at $\lambda_k=0.85$. Let $\mathbf q^\star$ denote the MAP activity hypothesis, $\varepsilon\triangleq1-\omega(\mathbf q^\star)$, and $\Delta_{\rm tr} \triangleq \operatorname{tr}\!\big(\mathbf P_{lr,t}^{\mathrm{MM},+}\big) - \operatorname{tr}\!\big(\mathbf P_{lr,t}^{+}(\mathbf q^\star)\big)$. Writing the right-hand side of~\eqref{eq:dpdaf_tau_bound} as $B_{\rm lem}$, the figure plots
$|\Delta_{\rm tr}|/B_{\rm lem}$ for $B_{\rm lem}>0$; unity marks the bound. The scatter display uses deterministic stratified subsampling, whereas all statistics use the full $8625$ retained AP-group-slot samples. For $(\text{ADC resolution},\rho_p)$ equal to $(2\text{-bit},0.1)$, $(2\text{-bit},0.5)$, and $(3\text{-bit},1)$, no bound violation is observed. The mean concentration error $\mathbb E[\varepsilon]$ decreases from $0.4827$ to $0.3734$ and $0.2630$, while MAP-pattern agreement increases from $50.43\%$ to $61.74\%$ and $76.52\%$. The corresponding maximum normalized trace gaps are $0.783439$, $0.832766$, and $0.951824$. Thus, some realizations approach the bound, although posterior concentration does not imply correct activity identification. Because ADC resolution and pilot power vary jointly, their individual effects are not isolated. These results support the trace-gap bound under the tested Gaussian-AQNM regimes, but not posterior calibration or the nonlinear physical-ADC model. The covariance results thus validate the analytical trends under their stated assumptions but do not determine the net-rate-preferred pilot length, which also depends on payload overhead, pilot reuse, activity uncertainty, and filtering complexity.

To validate Q-DPDAF rate evaluation independently of pilot-length selection, we consider one pilot group with $K=K_r=6$, $\tau_p=1$, $L=8$, $N=4$, and $|\rho|=0.95$. The resulting $2^{K_r}=64$ hypotheses eliminate the out-of-group loading approximation while retaining activity-dependent in-group quantization. We use $(b,\lambda_k)\in\{(1,0.90),(2,0.85),(3,0.82)\}$, with $20$ total posterior snapshots across four independent layouts per setting and $3\times10^4$ MC draws per snapshot.

Table~\ref{tab:mixture_rate_validation} compares direct MC, mixture-aware, and moment-matched conditional UatF rates. Direct MC draws a common posterior activity hypothesis across APs and samples the corresponding conditional Gaussian channels. The mixture-aware calculation evaluates the same moments analytically while preserving the shared AP hypothesis, whereas moment matching retains only AP-local posterior means and covariances. With snapshot-averaged rates $\overline R_{\rm MC}$, $\overline R_{\rm mix}$, and $\overline R_{\rm MM}$, define $e_{\rm mix} \triangleq 100\big| \frac{\overline R_{\rm mix}}{\overline R_{\rm MC}}-1 \big|$  and $e_{\rm MM}
\triangleq 100\big| \frac{\overline R_{\rm MM}}{\overline R_{\rm mix}}-1 \big|$. These aggregate errors are computed from unrounded rates and need not equal averages of snapshot-wise percentage errors.

The mixture-aware means agree with direct MC within $0.035\%$ in all settings. Across the $60$ snapshots, the pooled $95$th-percentile relative error is $0.7040\%$, with a maximum of $1.7965\%$ in the $1$-bit case. Moment matching yields aggregate errors of $0.0017\%$, $0.0740\%$, and $0.0291\%$; its pooled $95$th-percentile snapshot-wise error is $0.2144\%$, with a maximum of $3.8574\%$ in the $2$-bit case. Hence, close mean-rate agreement does not imply uniformly small snapshot-wise errors. Loss of shared-hypothesis cross-AP dependence may contribute to the larger moment-matching errors, although this experiment does not isolate that effect. Because ADC resolution and access probability vary jointly, their individual contributions are also not separable. All three evaluations use the same Q-DPDAF posterior and conditional Gaussian-AQNM model. Their agreement thus supports analytical evaluation of the posterior UatF moments within that model, rather than posterior calibration or the nonlinear physical-ADC model. The remaining pilot-length experiments use the mixture-aware expression as the within-model reference and moment matching as its lower-complexity approximation.

\subsection{Static Pilot-Length Tradeoffs and Complexity}

\begin{figure*}[!t]
\centering
\begin{minipage}[t]{.32\textwidth}
\centering
\vspace{0pt}\includegraphics[trim=0bp 0bp 0bp 11.1bp,clip,width=\linewidth]{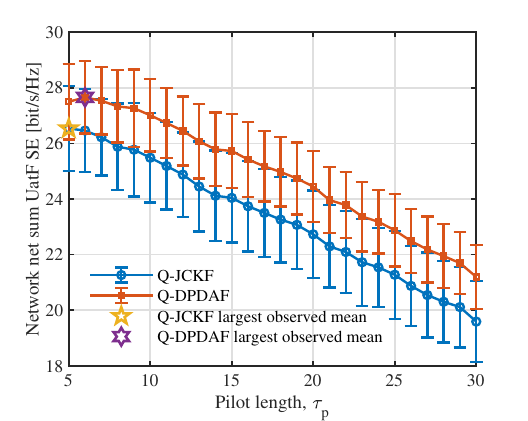}
\caption{Net sum UatF spectral efficiency versus pilot length at
$\lambda_k=0.85$. Curves show means over $20$ independent layouts;
error bars denote $95\%$ Student-$t$ confidence intervals.}
\label{fig:fig2}
\end{minipage}\hfill%
\begin{minipage}[t]{.32\textwidth}
\centering
\vspace{0pt}\includegraphics[trim=0bp 0bp 0bp 10.1bp,clip,width=\linewidth]{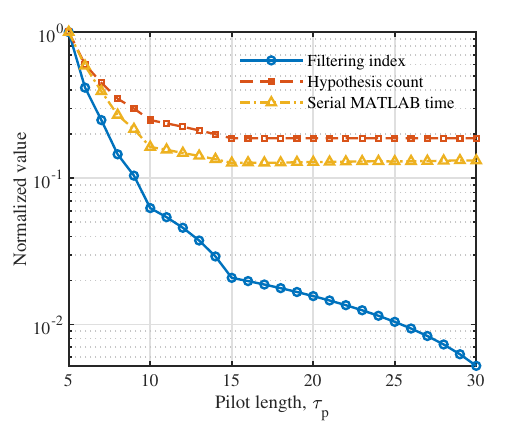}
\caption{Normalized Q-DPDAF filtering-work index,
activity-hypothesis count, and median serial MATLAB update time
versus pilot length for near-balanced groups.}
\label{fig:fig3}
\end{minipage}\hfill%
\begin{minipage}[t]{.32\textwidth}
\centering
\vspace{0pt}\includegraphics[trim=0bp 0.1bp 0bp 11.1bp,clip,width=\linewidth]{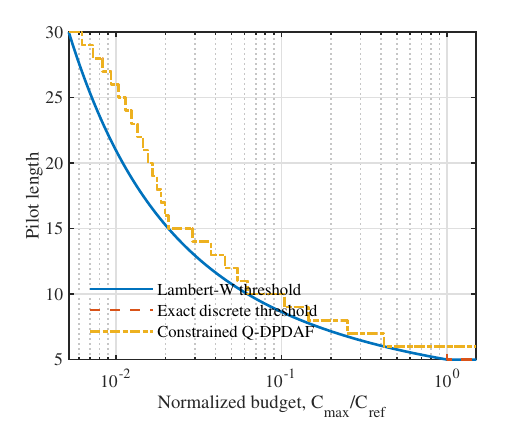}
\caption{Complexity-feasibility thresholds and constrained Q-DPDAF
pilot-length selection versus normalized processing budget.}
\label{fig:fig4}
\end{minipage}%
\end{figure*}

Fig.~\ref{fig:fig2} shows the net sum UatF spectral efficiency, including the payload prelog, for Q-JCKF and Q-DPDAF over $\tau_p=5,\ldots,30$ with fixed per-symbol pilot power, $2$-bit ADCs, and user speed $15$~m/s. Over $20$ independent layouts, the largest observed means are $26.5336$~bit/s/Hz for Q-JCKF at $\tau_p=5$ and $27.6511$~bit/s/Hz for Q-DPDAF at $\tau_p=6$. The neighboring differences are not statistically resolved. For Q-JCKF, the paired difference between $\tau_p=5$ and $6$ is $0.0748$~bit/s/Hz, with a $95\%$ Student-$t$ CI of
$[-0.2652,0.4147]$. For Q-DPDAF, the differences between $\tau_p=6$ and $5$, and between $6$ and $7$, are $0.1541$ and $0.1189$~bit/s/Hz, with CIs of $[-0.2090,0.5173]$ and $[-0.3544,0.5923]$, respectively. Thus, these are sample-mean maximizers on the tested grid, not statistically established unique expected-rate optima. Because the sweep begins at $\tau_p=5$, it also does not establish the optimum over the full $\mathcal P_{\rm feas}$, particularly for Q-JCKF whose largest mean occurs at the tested boundary. At $\tau_p=30$, the mean rates fall to $19.5906$ and $21.1969$~bit/s/Hz for Q-JCKF and Q-DPDAF, reductions of $26.2\%$ and $23.3\%$ from their respective observed maxima. Thus, the covariance improvement established in Section~III-B need not yield a higher net rate under random access; the observed behavior reflects the tradeoff among payload overhead, pilot reuse, and tracking-dependent physical-layer performance.

Fig.~\ref{fig:fig3} compares the normalized Q-DPDAF filtering-work index $\sum_r2^{K_r}K_r^2$, activity-hypothesis count $\sum_r2^{K_r}$, and median serial MATLAB update time, using $\tau_p=5$ as reference. Timing covers filtering updates only and excludes geometry/channel generation, pilot-observation construction, hypothesis preparation, rate evaluation, and plotting. Increasing $\tau_p$ from $5$ to $30$ reduces the filtering index from $11520$ to $60$ ($192$-fold), the hypothesis count from $320$ to $60$ ($5.33$-fold), and the median update time from $361.78$ to $47.78$~ms ($7.57$-fold); the maximum IQR-to-median ratio is $5.0\%$. For $\tau_p\geq15$, all groups contain at most two users, so the hypothesis count remains $60$, while the filtering index decreases from $240$ to $60$ and update time levels near $46$-$48$~ms. Thus, hypothesis count alone does not capture the stronger group-size dependence of the analytical filtering workload. The correlations of log update time with the log filtering index and log hypothesis count are $0.9057$ and $0.9966$, respectively. For this implementation, update time is thus more strongly associated with hypothesis count; this does not identify individual sources of implementation overhead. The leading-order index remains the analytical workload metric of Section~IV-B, whereas the MATLAB measurements are implementation-specific timings rather than exact operation counts or end-to-end latency.

Fig.~\ref{fig:fig4} compares the continuous Lambert-$W$ threshold, the exact near-balanced minimum feasible length $\tau_{p,C}$, and the constrained Q-DPDAF selection $\tau_{p,CA}^{\star}$ versus $C_{\max}/C_{\rm ref}$, where $C_{\rm ref}=C_{\rm D}^{\rm bal}(5)$. The constrained selector maximizes the Q-DPDAF sample-mean net rate of Fig.~\ref{fig:fig2} over feasible $\tau_p=5,\ldots,30$, without reconfiguration penalties. The Lambert-$W$ relaxation gives a necessary continuous threshold and lower-bounds the exact integer threshold determined by the near-balanced workload of Section~IV-B. At $C_{\max}=C_{\rm ref}$, $\tau_{p,C}=5$ while $\tau_{p,CA}^{\star}=6$, showing that the shortest feasible pilot need not maximize net rate. Reducing $C_{\max}/C_{\rm ref}$ to $0.25$ and $0.0625$ raises both the exact threshold and selected length to $7$ and $10$, respectively; the unconstrained sample-mean maximizer is then infeasible and the observed feasible rates favor the shortest admissible length. No tested pilot is feasible for $C_{\max}/C_{\rm ref}<1/192$. Hence, the processing budget can remove rate-preferred short pilots and alter the selection. These decisions remain empirical maximizers over the tested grid, and $C_{\rm D}^{\rm bal}$ is a filtering-work model rather than an execution-latency guarantee.

\subsection{Adaptive and Low-Complexity Pilot Selection}

\begin{figure*}[!t]
\centering
\subfloat{
    \includegraphics[trim=0bp 22.5bp 0bp 10.1bp,clip,width=0.45\textwidth]{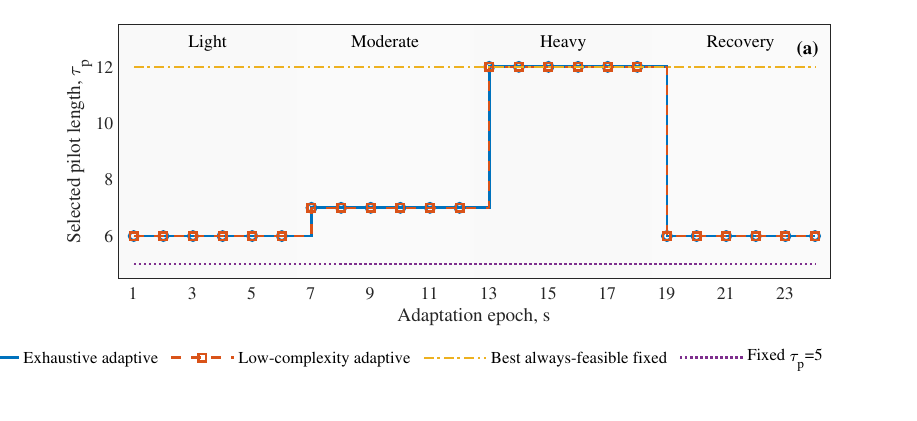}
    \label{fig:fig5a}
}
\hfill
\subfloat{
    \includegraphics[trim=0bp 0bp 0bp 10.5bp,clip,width=0.25\textwidth]{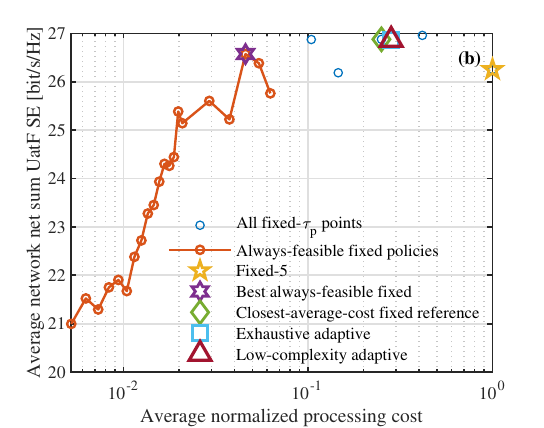}
    \label{fig:fig5b}
}
\hfill
\subfloat{
    \includegraphics[trim=0bp 0bp 0bp 11.8bp,clip,width=0.25\textwidth]{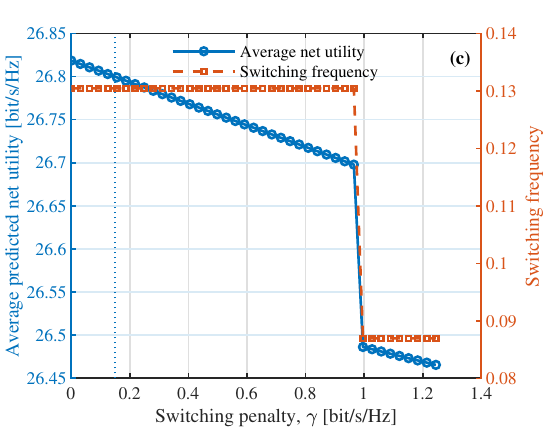}
    \label{fig:fig5c}
}
\caption{Adaptive and low-complexity pilot-length selection under a controlled time-varying operating sequence. From left to right: (a) Selected pilot length versus adaptation epoch. (b) Average network net sum UatF spectral efficiency. (c) Average predicted net utility and switching frequency.}
\label{fig:fig5}
\end{figure*}

We evaluate the Q-DPDAF selector over $24$ epochs spanning light, moderate, heavy, and recovery regimes. Pilot-access probability, temporal correlation, and processing budget vary jointly, while user count, ADC resolution, and pilot-power policy remain fixed. The low-complexity curve uses the warm-start neighbor search of Section~IV-D, with exhaustive selection as reference; both use the same regime-specific feasible sets, operating sequence, grouping, and budgets. Unless stated otherwise, $\gamma_s\equiv\gamma=0.15$~bit/s/Hz. For this controlled experiment, each regime-average simulated log-rate sequence is projected onto the discrete-concave set over its feasible pilot lengths. Both selectors use this common predictor, while Fig.~\ref{fig:fig5b} evaluates achieved rates from the original unprojected simulation means. The experiment thus assesses search performance conditional on a certified one-crossing predictor rather than establishing one-crossing for the raw rates. Let $\overline R_{{\rm net},s}^{\rm D}(\tau_p)$ denote the predicted Q-DPDAF net rate defined in Section~IV-C, and let $R_{{\rm net},s}^{\rm D,ach}(\tau_p)$ denote the corresponding unprojected simulated rate used for performance evaluation. For a fixed pilot length, $J_{\rm fix}(\tau_p) = \frac{1}{S}\sum_{s=1}^{S} R_{{\rm net},s}^{\rm D,ach}(\tau_p)$ and $\mathcal P_{\rm fix} = \bigcap_{s=1}^{S}\mathcal P_{{\rm C},s}^{\rm D}$. The best always-feasible fixed benchmark is $\tau_{p,\rm fix}^{\star} \in \arg\max_{\tau_p\in\mathcal P_{\rm fix}} J_{\rm fix}(\tau_p)$. It is feasible throughout the operating sequence, whereas the nominal $\tau_p=5$ reference is retained separately and need not satisfy every epoch budget.

In Fig.~\ref{fig:fig5a}, exhaustive and warm-start selection agree in all $24$ epochs, choosing $\tau_p=6$, $7$, $12$, and $6$ over epochs $1$--$6$, $7$--$12$, $13$--$18$, and $19$--$24$, respectively. The heavy-regime budget excludes shorter pilots, which become feasible during recovery. Because pilot activity, temporal correlation, and budget vary jointly, their individual effects are not isolated. Mean candidate-rate evaluations decrease from $24.250$ to $3.042$ per epoch, an $87.46\%$ reduction. The best always-feasible fixed length is $\tau_p=12$, whereas $\tau_p=5$ violates the budget in $12$ epochs ($50\%$). Fig.~\ref{fig:fig5b} compares the $24$-epoch mean achieved net sum UatF spectral efficiency with mean Q-DPDAF filtering cost normalized by $C_{\rm ref}=C_{\rm D}^{\rm bal}(5)$. Fixed-$\tau_p$ points may be infeasible in some epochs; only those satisfying every epoch budget belong to the always-feasible set. Both adaptive selectors achieve $26.86427$~bit/s/Hz at normalized cost $0.28229$, whereas the best always-feasible fixed benchmark, $\tau_p=12$, achieves $26.57203$~bit/s/Hz at cost $0.04583$. Adaptation thus gains $0.29224$~bit/s/Hz ($1.10\%$) while preserving epoch-wise feasibility. The fixed reference closest to the adaptive average cost on the logarithmic cost scale is $\tau_p=7$, with $26.87637$~bit/s/Hz at cost $0.25$, only $0.01210$~bit/s/Hz above the adaptive mean. However, it violates the processing budget in $25\%$ of the epochs, so similar average cost does not imply epoch-wise feasibility.

Fig.~\ref{fig:fig5c} examines the constant switching penalty $\gamma$ in~\eqref{eq:constant_switching_cost}. The left axis gives average predicted switching-adjusted utility and the right axis the switching fraction over $23$ inter-epoch transitions. For $\gamma\lesssim1$~bit/s/Hz, the selector makes three switches ($3/23\simeq0.1304$); near $\gamma=1$~bit/s/Hz, the count drops to two ($2/23\simeq0.0870$), accompanied by a discrete trajectory change and utility drop. This change combines the modified trajectory and switching penalty and does not isolate the suppressed transition. Consistent with Proposition~4, switching requires the predicted gain to exceed $\gamma$ when the previous configuration remains feasible; otherwise, infeasibility may force reconfiguration. Because the implementation applies this rule explicitly, the $41$-point sweep illustrates its hysteresis behavior rather than independently validating Proposition~4.

\begin{table}[!tb]
\centering
\caption{Low-Complexity Pilot-Length Selection for Different
Feasible-Set Sizes}
\label{tab:low_complexity_selector}
\setlength{\tabcolsep}{1.8pt}
\begin{tabular}{@{}l*{5}{c}@{}}
\toprule
& \multicolumn{5}{c}{Feasible-set size $M$} \\
\cmidrule(l){2-6}
Method & 6 & 10 & 14 & 18 & 21 \\
& \multicolumn{5}{c}{Mean eval.\ /\ 95th pct.} \\
\midrule
Exhaustive & 6.00/6 & 10.00/10 & 14.00/14 & 18.00/18 & 21.00/21 \\
Certified binary search & 3.00/6 & 6.50/8 & 7.25/9 & 8.00/10 & 8.75/11 \\
Warm-start neighbor search & 4.38/6 & 6.48/10 & 8.48/14 & 10.28/18 & 11.77/21 \\
\midrule
\multicolumn{6}{@{}l}{For every method and $M$: $P_{\rm agree}=1.000$, $P_{\rm fb}=0.000$;}\\
\multicolumn{6}{@{}l}{Mean loss (\%) $=0.000$; Worst loss (\%) $=0.000$.}\\
\bottomrule
\end{tabular}
\end{table}

Table~\ref{tab:low_complexity_selector} compares exhaustive, certified binary, and warm-start searches for $M\in\{6,10,14,18,21\}$ feasible candidates. The benchmark uses the same certified discrete-concave predictor as Fig.~\ref{fig:fig5}; hence, it measures search effort conditional on the one-crossing certificate. Candidate-evaluation counts exclude construction or verification of that certificate. Warm-start results include all $j_0=1,\ldots,M$ in each tested regime. Here, $P_{\rm agree}$ is agreement with exhaustive selection, rate loss is relative to the exhaustive net rate, and $P_{\rm fb}$ is the fallback frequency. At $M=21$, certified binary search reduces the mean evaluations from $21$ to $8.75$ ($58.3\%$), with a $95$th-percentile count of $11$. Warm-start search requires $11.77$ evaluations on average ($43.9\%$ reduction), although its $95$th percentile reaches $21$ because the effort depends on the initial-to-optimum displacement $d_s$. Across all tested $M$, both searches reproduce the exhaustive decisions on the certified predictor ($P_{\rm agree}=1$), with zero observed mean/worst rate loss and no fallback. These savings concern  candidate-rate evaluations rather than end-to-end execution time; if one-crossing cannot be certified inexpensively, exhaustive selection remains the exact reference. Agreement over the tested $24$ epochs also does not establish long-horizon optimality.

\subsection{Operating-Regime and Pilot-Power Sensitivity}

\begin{figure*}[!t]
\centering
\subfloat{
    \includegraphics[trim=0bp 0bp 0bp 0.1bp,clip,width=0.3\textwidth]{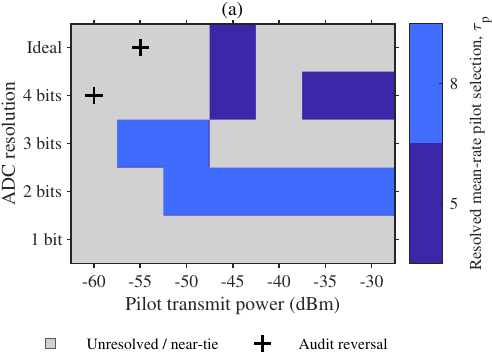}
    \label{fig:fig6a}
}
\hfill
\subfloat{
    \includegraphics[trim=0bp 0bp 0bp 0bp,clip,width=0.3\textwidth]{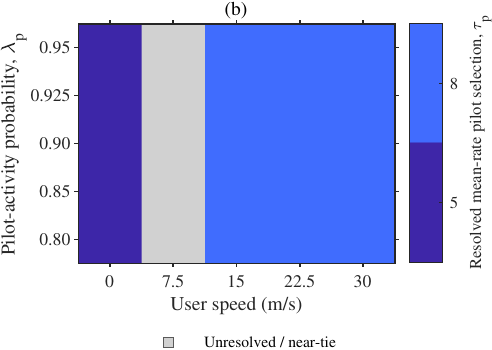}
    \label{fig:fig6b}
}
\hfill
\subfloat{
    \includegraphics[trim=0bp 0bp 0bp 12.1bp,clip,width=0.22\textwidth]{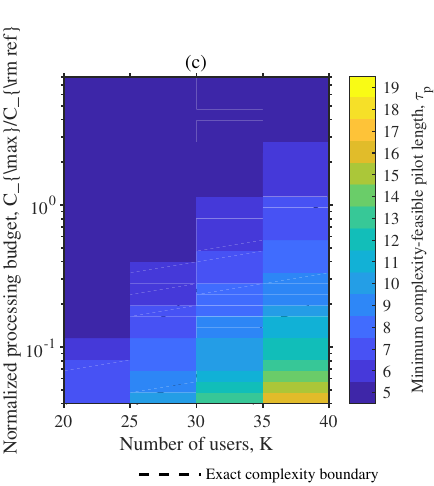}
    \label{fig:fig6c}
}
\caption{Operating-regime dependence of pilot-length selection and processing feasibility. The same color denotes a given $\tau_p$ across all panels. From left to right: (a) Audit-resolved pilot selection versus pilot power and ADC resolution. (b) Audit-resolved pilot selection versus user speed and pilot activity. (c) Minimum complexity-feasible pilot length versus user load and processing budget.}
\label{fig:fig6}
\end{figure*}

Fig.~\ref{fig:fig6} separates rate preferences resolved by the paired audit from deterministic processing feasibility. Panels (a) and (b) use independent rank and audit streams: a ranked candidate is resolved only if its paired rate advantage over every audited competitor has a positive $95\%$ Student-$t$ CI lower endpoint. Otherwise the comparison is unresolved; an audit reversal occurs if an audited competitor is significantly better. Panel (c) gives the minimum complexity-feasible pilot length. Under fixed per-symbol pilot power, Fig.~\ref{fig:fig6a} varies pilot power from $-60$ to $-30$~dBm over $1$-$4$-bit and ideal ADCs. Among $35$ operating points, $11$ are resolved, $22$ remain unresolved or near-tied, and two are audit reversals at $4$-bit/$-60$~dBm and ideal-ADC/$-55$~dBm; no $1$-bit point is resolved. Among resolved cases, $\tau_p=8$ is favored for $2$-bit ADCs from $-50$ to $-30$~dBm and for $3$-bit ADCs at $-55$ and $-50$~dBm, whereas $\tau_p=5$ is resolved for $4$-bit ADCs at $-45$, $-35$, and $-30$~dBm and for ideal ADCs at $-45$~dBm. The paired mean-rate advantage over the strongest audited alternative ranges from approximately $0.194$ to $0.618$~bit/s/Hz. Thus, the resolved points show distinct preferences, while the large unresolved region-particularly under coarse quantization-implies neither a unique preferred length nor rate equivalence.

Fig.~\ref{fig:fig6b} considers $v\in\{0,7.5,15,22.5,30\}$~m/s and $\lambda_k\in\{0.8,0.85,0.9,0.925,0.95\}$. The audit resolves $20$ of $25$ points with no reversals. For every tested $\lambda_k$, $\tau_p=5$ is resolved at $v=0$ and $\tau_p=8$ at $v\in\{15,22.5,30\}$~m/s. All points at $v=7.5$~m/s remain unresolved: their sample means favor $\tau_p=5$, but paired gaps of $0.059$--$0.295$~bit/s/Hz have CIs containing zero. The sampled grid thus supports a mobility-dependent change in resolved preference without locating the transition speed; varying $\lambda_k$ over the tested grid does not change this pattern.

Fig.~\ref{fig:fig6c} reports $\tau_{p,\min}^{\mathrm{feas}}(K,\allowbreak{}C_{\max}) =
\min\!\bigl\{ \tau_p\in\mathcal P_{\mathrm{feas}}\cap\{5,\allowbreak{}\ldots,\allowbreak{}K\}:\allowbreak C_{\mathrm D}^{\mathrm{bal}}(\tau_p;K)\le C_{\max}\bigr\}$, for $K\in\{20,25,30,35,40\}$ and
$C_{\max}/C_{\rm ref}\in[0.04,8]$, where $C_{\rm ref}=C_{\mathrm D}^{\rm bal}(5;30)$. The dashed curves are the exact near-balanced complexity boundaries. In increasing order of $K$, the minimum feasible lengths are $\{5,5,5,5,5\}$ at $C_{\max}/C_{\rm ref}=8$, $\{5,5,6,7,8\}$ at $0.96$, $\{6,8,10,12,14\}$ at $0.097$, and
$\{7,10,13,16,19\}$ at $0.04$. For $K=40$, the threshold thus rises from $5$ to $19$ as the normalized budget decreases from $8$ to $0.04$. The staircase boundaries follow the exact near-balanced workload in~\eqref{eq:dpdaf_complexity_near_balanced}: larger $K$ increases group occupancies and hypothesis-processing work, while longer pilots reduce both. Thus, Figs.~\ref{fig:fig6a} and~\ref{fig:fig6b} assess the resolution of rate-based preferences, whereas Fig.~\ref{fig:fig6c} determines processing feasibility. The budget first removes inadmissible lengths, after which the estimated net rate ranks the remaining candidates. An unresolved audit limits confidence in that ranking but does not prevent discrete selection over the feasible set.

\begin{figure}[t]
\centering
\begin{minipage}[b]{0.48\columnwidth}
    \centering
    \includegraphics[trim=0bp 0bp 0bp 4.1bp,clip,width=\linewidth]{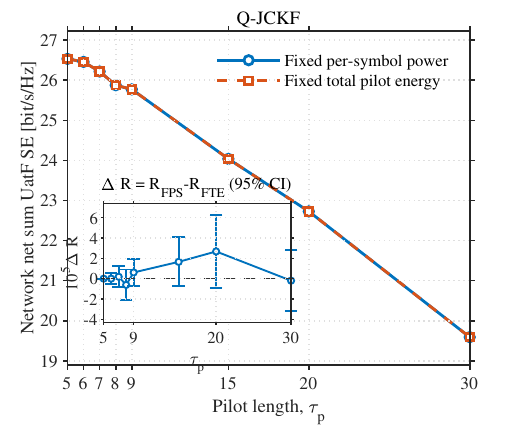}
\end{minipage}%
\hfill
\begin{minipage}[b]{0.48\columnwidth}
    \centering
    \includegraphics[trim=0bp 0bp 0bp 4.1bp,clip,width=\linewidth]{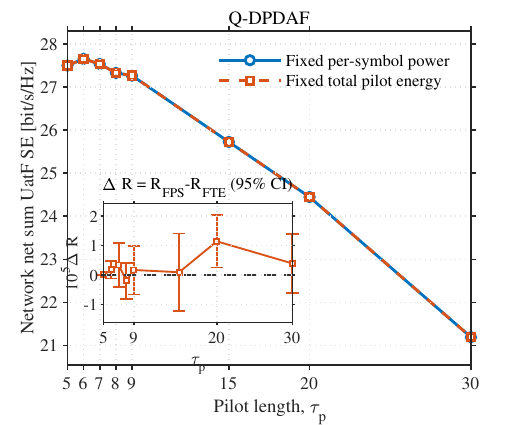}
\end{minipage}
\caption{Sensitivity of the network net sum UatF spectral efficiency to the pilot-power convention. From left to right: (a) Q-JCKF; (b) Q-DPDAF.}
\label{fig:fig7}
\end{figure}

Fig.~\ref{fig:fig7} compares fixed per-symbol power (FPS), $\rho_p=\rho_{p,\mathrm{ref}}$, with fixed total energy (FTE), $E_p=\tau_{\mathrm{ref}}\rho_{p,\mathrm{ref}}$ and $\rho_p^{\mathrm{FTE}}(\tau_p)=E_p/\tau_p$, using $\tau_{\mathrm{ref}}=5$. The policies coincide at $\tau_p=5$; at $\tau_p=30$, FTE uses $\rho_{p,\mathrm{ref}}/6$. The comparison covers $\tau_p\in\{5,6,7,8,9,15,20,30\}$ over $20$ independent layouts. Insets report the paired mean-rate difference $\Delta R=R_{\mathrm{FPS}}-R_{\mathrm{FTE}}$ and its $95\%$ Student-$t$ CI. For Q-JCKF [Fig.~\ref{fig:fig7}(a)], both policies have their largest observed mean, $26.533619$~bit/s/Hz, at $\tau_p=5$; the comparison with $\tau_p=6$ remains unresolved, consistent with Fig.~\ref{fig:fig2}. The largest absolute policy difference is $2.682\times10^{-5}$~bit/s/Hz at $\tau_p=20$, approximately $1.18\times10^{-4}\%$ of the mean rate, and no nonzero difference has a $95\%$ CI excluding zero. For Q-DPDAF [Fig.~\ref{fig:fig7}(b)], the largest observed mean remains at $\tau_p=6$, with $27.651144$~bit/s/Hz under FPS and $27.651142$~bit/s/Hz under FTE; neighboring comparisons again do not establish a unique preferred length. The largest absolute policy difference, $1.136\times10^{-5}$~bit/s/Hz at $\tau_p=20$, has a $95\%$ CI of $[2.490\times10^{-6},\,2.023\times10^{-5}]$~bit/s/Hz. Although the CI excludes zero, the difference is only $4.65\times10^{-5}\%$ of the corresponding $24.447$~bit/s/Hz mean rate and is practically negligible; all remaining non-reference CIs include zero. FPS and FTE thus produce no material change in either rate curve or in the short-pilot region favored by the observed means at this operating point. The trends in Fig.~\ref{fig:fig2} cannot be attributed solely to the increase in total pilot energy with $\tau_p$ under FPS. Likewise, the pilot-power dependence of tracking covariance established in Section~III does not produce a material change in the observed net-rate pilot-length preference in this experiment.

\section{Conclusion}

Building on the existing Q-JCKF/Q-DPDAF tracking and UatF-rate framework, this paper developed complexity-constrained pilot-length design for quantization-aware distributed massive MIMO with uncertain pilot activity. Under the stated matched benchmarks, pilot-length-dependent Q-JCKF covariance ordering was established for fixed per-symbol power and fixed total pilot energy, together with a scalar steady-state interpretation in terms of measurement information. For Q-DPDAF, a posterior-concentration bound quantified the trace gap between the moment-matched and dominant-hypothesis covariances without imposing pilot-length monotonicity. Integer net-rate optimization was then formulated under a per-slot filtering-work budget; near-balanced grouping was shown to minimize the modeled Q-DPDAF workload, while a Lambert-$W$ relaxation and exact integer costs characterize feasibility. An epoch-wise selector incorporates reconfiguration penalties and tracking-moment transfer, and certified one-crossing conditions enable low-complexity search. Operating-regime analysis separates rate-driven preferences from feasibility constraints across ADC resolution, pilot power, mobility, activity, user load, and processing budget. Numerical results support the covariance and UatF-rate analyses, demonstrate processing-feasible adaptation, reproduce exhaustive decisions with fewer candidate-rate evaluations under the tested certified predictors, and show limited sensitivity to the pilot-power convention. They also illustrate that covariance-minimizing pilots need not maximize processing-feasible net spectral efficiency. 

\reviewbodyfalse\spaceskip=0pt

\end{document}